\documentclass[lettersize,journal]{IEEEtran}
\usepackage{amsmath,amsfonts}
\usepackage{algorithmic}
\usepackage{array}
\usepackage[caption=false,font=normalsize,labelfont=sf,textfont=sf]{subfig}
\usepackage{textcomp}
\usepackage{stfloats}
\usepackage{url}
\usepackage{verbatim}
\usepackage{graphicx}
\usepackage{pdfpages}   

\usepackage{enumerate}
\usepackage{outlines}
\usepackage{textcomp} 
\usepackage[table]{xcolor}
\usepackage{tikz}

\usepackage{media9}     

\usepackage{soul,color} 

\usepackage{hyperref}
\usepackage{siunitx}
\def\defaultcolsep{\tabcolsep}	

\def\BibTeX{{\rm B\kern-.05em{\sc i\kern-.025em b}\kern-.08em
    T\kern-.1667em\lower.7ex\hbox{E}\kern-.125emX}}
\usepackage{balance}

\newcommand\submittedtext{%
  \footnotesize This work has been submitted to the IEEE for possible publication. Copyright may be transferred without notice, after which this version may no longer be accessible.}
\newcommand\submittednotice{%
\begin{tikzpicture}[remember picture,overlay]
\node[anchor=south,yshift=10pt] at (current page.south) {\fbox{\parbox{\dimexpr0.65\textwidth-\fboxsep-\fboxrule\relax}{\submittedtext}}};
\end{tikzpicture}%
}

\newcommand\copyrighttext{%
  \footnotesize \textcopyright \the\year{} IEEE. Personal use of this material is permitted. Permission from IEEE must be obtained for all other uses, including reprinting/republishing this material for advertising or promotional purposes, collecting new collected works for resale or redistribution to servers or lists, or reuse of any copyrighted component of this work in other works.}

\makeatletter
\let\SavedMaketitle\maketitle
\let\SavedAtMaketitle\@maketitle
\let\SavedThanks\thanks
\newcommand{\RestoreMaketitle}{%
  \let\maketitle\SavedMaketitle
  \let\@maketitle\SavedAtMaketitle
  \let\thanks\SavedThanks}

\let\SavedAddtocontents\addtocontents
\def\@tocext{toc}
\long\def\SkipTocAddtocontents#1#2{%
  \def\@tempa{#1}\ifx\@tempa\@tocext\else\SavedAddtocontents{#1}{#2}\fi}
\newcommand{\DisableToc}{\let\addtocontents\SkipTocAddtocontents}
\newcommand{\EnableToc}{\let\addtocontents\SavedAddtocontents}
\makeatother

\begin{document}

\DisableToc


\markboth{Kappel \MakeLowercase{\textit{et al.}}: EEG Front-End With Active Shielding for Dry-Contact Electrode Recordings}
{}

\title{EEG Front-End With Active Shielding for Dry-Contact Electrode Recordings}
\author{Simon L. Kappel\textsuperscript{1},~\IEEEmembership{Member,~IEEE}, and Preben Kidmose\textsuperscript{1},~\IEEEmembership{Senior~Member,~IEEE}
\thanks{\textsuperscript{1}S. L. Kappel and P. Kidmose are with Department of Electrical and Computer Engineering, Aarhus University, DK-8200 Aarhus N, Denmark.}
}

\maketitle

\submittednotice

\begin{abstract}
Dry-contact EEG electrodes facilitate long-term wearable recordings with improved usability, but their high and variable electrode-skin impedance places high demands on the electrical performance of the recording instrumentation.
This work presents and characterizes an EEG front-end designed for passive dry-contact electrodes. The 8-channel front-end integrates individual active shielding for each channel, configurable referencing and common-mode feedback, and 24-bit analog-to-digital conversion on a compact printed circuit board using commercially available components.
Active shielding reduced capacitive interference coupling to the electrode leads by \SIrange{64}{67}{\decibel}. With common-mode feedback enabled, the common-mode rejection ratio at \SI{10}{\hertz} was \SI{104}{\decibel} without electrode impedance mismatch and \SI{97.3}{\decibel} with a \SI{1}{\mega\ohm} mismatch. The input impedance was \SI{3.19}{\giga\ohm} at \SI{10}{\hertz}, corresponding to an effective input capacitance of \SI{5.1}{\pico\farad}. 
The input-referred noise was \SI{0.70}{\micro\volt}$_\mathrm{rms}$ over \SIrange{0.1}{70}{\hertz}. The input current noise did not limit performance, as thermal noise dominated even for a \SI{1}{\giga\ohm} source resistance.
Physiological validation demonstrated statistically significant 40-Hz auditory steady-state responses in 50 participants.
The proposed front-end balances key electrical performance parameters to enable high-quality recordings with passive dry-contact electrodes, providing a research platform for advancing wearable EEG technology towards more user-friendly systems for long-term use.
\end{abstract}


\section{Introduction}
\label{sec:introduction}

Wearable and ambulatory EEG systems enable brain monitoring in everyday-life settings, opening new opportunities for long-term assessment of brain activity \cite{CassonWearableEEG2019,NassibiBioBoard2025,Debener2015,HoonLee2014,Norton2015,Kidmose2013}. Dry-contact electrodes offer practical advantages for brain monitoring in these settings, including minimal preparation, improved tolerance during prolonged recordings, and ease of use \cite{Fiedler2015,VasconcelosArchElectrodeNovel2021,Kappel2015,Chi2010}. However, compared with conventional wet electrodes, dry-contact electrodes typically exhibit higher and more variable electrode-skin impedances, requiring careful optimization of the EEG front-end \cite{Kappel2015,Chi2010,Kappel2022elec}. Several approaches have been proposed to address these challenges, including active electrodes and passive electrodes combined with active shielding.

Active electrodes integrate amplification directly into the electrode, buffering the high-impedance electrode signal before it enters the interconnecting cable and thereby reducing its susceptibility to external interference. Several studies have reported high performance of active electrodes for dry-contact EEG measurements \cite{xuActiveElectrodesReview2017,xuActiveElectrodes2014,Chi2012,Zhou2016}. However, active electrodes are inherently more complex to manufacture and can be challenging to miniaturize for small form factors such as ear-EEG \cite{Kappel2018dry}.

Active shielding, on the other hand, buffers the high-impedance electrode signal using a voltage follower that drives the shield of the electrode cable \cite{Jiang2018,SpinelliActiveShield2010,spinelli2010insulating}. 
Driving the shield with a low-output-impedance buffer reduces capacitive coupling from external noise sources to the high-impedance signal conductor. In addition, it substantially reduces the effective capacitance of the cable as seen from the electrode, thereby increasing the effective input impedance of the recording system.

Active electrodes and active shielding can significantly reduce interference coupled to the electrode leads, but they do not eliminate the need to carefully optimize the rest of the front-end design to obtain low-noise recordings. A high-performance EEG front-end must balance several critical performance parameters, including high common-mode rejection and input impedance, as well as low voltage and current noise. 

Common-mode noise can couple from environmental noise sources to the body and recording system through various paths \cite{Huhta1973interference}. In real-world environments, such noise sources are often difficult to control, making high common-mode rejection a critical requirement for EEG front-ends intended for real-world applications. In addition, the variable impedance of dry-contact electrodes can result in imbalanced electrode impedances, which convert common-mode signals into differential-mode signals at the amplifier input through the so-called ``potential divider effect'' \cite{Degen2011portableDevices,Kappel2022elec}. To minimize this effect, the front-end should have an input impedance that is orders of magnitude higher than the electrode impedance \cite{Guerrero2018highinputimpedance}. The overall common-mode rejection can be further improved by implementing a common-mode feedback loop, which drives the common-mode potential of the front-end toward the body potential, thereby reducing the common-mode voltage at the amplifier inputs. For DC-coupled EEG front-ends, the input bias current must also be minimized to reduce the voltage drop across the electrode-skin interface, which could otherwise saturate the amplifier. Finally, low intrinsic front-end noise is required to achieve a suitable signal-to-noise ratio when measuring low-amplitude EEG signals through high-impedance dry-contact electrodes.

To address these requirements, this paper presents the design and implementation of a complete EEG front-end based on commercially available components. The front-end is optimized for dry-contact EEG measurements using passive electrodes with active shielding, and seeks to balance input and circuit characteristics to achieve low noise and high suppression of common-mode interference. The presented system implements the complete EEG signal acquisition chain, from the electrode interface through analog signal conditioning to analog-to-digital conversion. To provide a comprehensive understanding of the design choices and their impact on performance, we include detailed circuit schematics, PCB layout considerations, and characterization results.
This work aims to contribute to the development of practical, high-performance EEG systems suitable for real-world applications, where usability, comfort, and signal integrity are paramount. 
In addition, we quantify the effect of active shielding by measuring the suppression of capacitively coupled noise in a realistic setup, demonstrating the effectiveness of the approach in practical applications.

\section{Analog Front-End Design}
\label{sec:Analog Front-End Design}
\begin{figure}[tbh]
	\centering
	\includegraphics[width=\columnwidth]{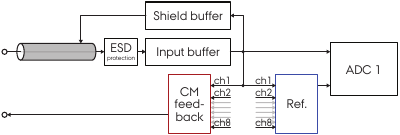}
	\caption{Design of one channel of the EEG front-end, showing the electrode input on the left, followed by ESD protection, the input buffer, shield buffer connected to the shield of the electrode cable, configurable common-mode (CM) feedback (red) connected to an electrode, configurable reference (blue), and finally analog-to-digital conversion (ADC 1).}
	\label{fig:SystemBlockdiagram}
\end{figure}

The proposed analog front-end (AFE) is designed for high-impedance electrophysiological recordings, with a focus on minimizing noise and maximizing signal integrity. The architecture balances critical performance parameters including high input impedance, low voltage and current noise, high common-mode rejection, and high electromagnetic interference (EMI) immunity. Furthermore, the design provides configurable reference and common-mode feedback circuitry to support a wide range of measurement configurations. In the following sections, we describe each of the design aspects in detail, including the rationale behind component selection and circuit topology. The overall design is illustrated in Fig. \ref{fig:SystemBlockdiagram}, highlighting the signal flow from electrode inputs to the analog-to-digital conversion (ADC) stage.

\subsection{Active shielding}
\label{subsec:design_active_shielding}
The essential function of the front-end is to measure the electrical potentials from biopotential electrodes. Each electrode is connected to the front-end circuitry through a shielded cable, with the cable core connected to a unity-gain buffer (input buffer). The buffer provides a high input impedance, which minimizes loading of the electrode. It also provides a low, well-defined output impedance for the subsequent circuitry.

\begin{figure}[tb]
	\centering
	\includegraphics[width=1\columnwidth]{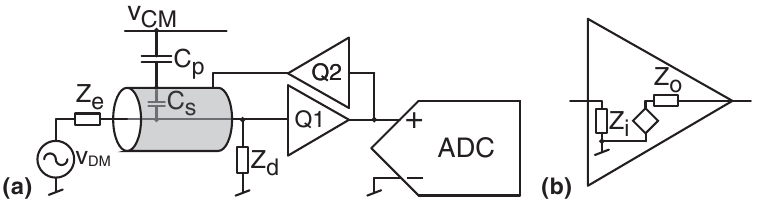}
	\caption{Sketch of the active shielding design. \textbf{(a)} $V_{\mathrm{DM}}$ models a differential-mode signal in the body, with an associated electrode-skin impedance, $Z_{\mathrm{e}}$. The signal is transmitted through a coaxial cable to the input buffer Q1, connected to the shield buffer Q2, which drives the shield of the cable. The parasitic capacitance between the core and shield is denoted $C_\mathrm{S}$, and the capacitive coupling of external noise to the shield is denoted $C_\mathrm{P}$. The ESD protection circuit is represented by its impedance, $Z_\mathrm{d}$. \textbf{(b)} The input and output impedances of Q1 and Q2.}
	\label{fig:ActiveShielding}
\end{figure}

The front-end employs active shielding to reduce the effects of parasitic capacitance and electromagnetic interference \cite{spinelli2010insulating}. As illustrated in Fig. \ref{fig:ActiveShielding}, the output of the input buffer, Q1, is fed through a second unity-gain buffer, Q2, to actively drive the shield of the electrode cable. Consequently, the potential on the shield is maintained at approximately the same potential as the cable core, minimizing the voltage across the parasitic capacitance, $C_\mathrm{S}$, between the core and shield, and thereby minimizing the associated displacement current. As a result, the effective value of $C_\mathrm{S}$ is reduced, effectively increasing the input impedance. With the proposed design, the input impedance of the front-end is limited by the input impedance, $Z_\mathrm{i}$, of Q1, the impedance of the electrostatic discharge (ESD) protection, $Z_\mathrm{d}$, and the uncompensated part of $C_\mathrm{S}$.
External noise couples to the shield through $C_\mathrm{P}$, creating a voltage division with the output impedance, $Z_\mathrm{o}$, of Q2. These considerations motivate component selection to minimize the output impedance of Q2 and maximize the input impedance of Q1.
The shield is driven by a separate buffer, Q2, to avoid coupling an electrical load on the shield to the output of Q1, which would compromise the impedance balance of the differential signal path to subsequent circuitry, and thereby reduce common-mode rejection.

\subsection{Common-mode rejection}
\label{subsec:design_commonmode_rejection}
\begin{figure}[tb]
	\centering
	\includegraphics[width=0.7\columnwidth]{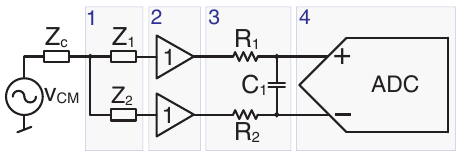}
	\caption{The common-mode rejection ratio of the design is defined by a combination of factors, as highlighted by sections 1 to 4 in the sketch.}
	\label{fig:design_analysis_cmrr}
\end{figure}

In electrophysiological recordings, common-mode interference can be substantially larger than the differential-mode electrophysiological signals of interest. Common-mode interference may originate from various sources, including power-line interference, environmental electromagnetic fields, and cable movement. Consequently, the ability of the front-end to reject common-mode signals relative to differential-mode signals, quantified by the common-mode rejection ratio (CMRR), is of crucial importance. The CMRR of the front-end circuit is determined by a combination of factors, illustrated in Fig. \ref{fig:design_analysis_cmrr} and described below:
\begin{enumerate}
	\item \textit{Electrode impedance mismatch.} The electrode-skin interface can exhibit substantial impedance variability across electrodes, resulting in the conversion of common-mode signals into differential-mode signals. The magnitude of this common-mode-to-differential conversion depends on the electrode impedance mismatch relative to the input impedance of the front-end \cite{spinelli2010insulating}. Consequently, a high and well-matched input impedance is essential for minimizing the effect of electrode impedance mismatch on the CMRR.
	\item \textit{Buffer gain mismatch.} Ideally, the input buffers have a gain of 1, but in practice, there are small gain mismatches between the input buffers of the channels, which reduce the CMRR. The gain mismatch is dependent on the tolerance of the components in the buffer circuit, and can be minimized by careful component selection.
	\item \textit{Differential filter mismatch.} The differential filter is designed to attenuate high-frequency noise to prevent aliasing in the ADC stage. However, the resistors in the filter creates a voltage division with the input impedance of the ADC, as shown in Fig. \ref{fig:design_analysis_cmrr}. Thus, a mismatch between the two filter resistors, $R_{1}$ and $R_{2}$, or between the corresponding ADC input impedances, will reduce the CMRR.
	\item \textit{ADC common-mode rejection.} The CMRR of the ADC is a key performance parameter specified by the device manufacturer and should be carefully considered when selecting the ADC.
\end{enumerate}
The overall CMRR of the front-end can be approximated by
\begin{equation}
\frac{1}{\mathrm{CMRR}} \approx \frac{1}{\mathrm{CMRR}_1} + \frac{1}{\mathrm{CMRR}_2} + \frac{1}{\mathrm{CMRR}_3} + \frac{1}{\mathrm{CMRR}_4}
\label{eq:cmrr_combined}
\end{equation}
Thus, every circuit section contributes to the overall CMRR, and the sections with the lowest CMRR has the greatest impact. Consequently, all circuit sections should be designed to achieve sufficiently high CMRR to ensure a high overall CMRR.
\subsubsection{Input impedance}
\label{subsec:design_input_impedance}
As highlighted above, a high input impedance of the front-end is critical to obtain a high CMRR, especially when measuring with dry-contact electrodes, which exhibit high and variable impedance \cite{Kappel2015, Chi2010}. The input impedance of the front-end is determined by the input impedance of the buffer and by any other circuitry connected to the buffer input. Thus, in the proposed design, the ESD protection circuit, illustrated in Fig. \ref{fig:SystemBlockdiagram}, will influence the input impedance, and must be optimized to minimize its effect. 

\subsection{Noise}
\label{subsec:design_noise}
The total noise comprises external interference coupling to the front-end and intrinsic noise generated by the front-end circuitry. External interference is mitigated by active shielding and high common-mode rejection, as described above.

Intrinsic circuit noise originates from the stochastic nature of charge transport and thermal motion of charge carriers in electronic components. In circuit analysis, this noise is commonly modeled by equivalent input voltage and current noise sources for each active component, together with the thermal noise of the impedances in the signal path.

In practice, minimizing intrinsic noise therefore requires particular attention to (i) the current noise of the input buffer multiplied by the source (electrode) impedance, (ii) the voltage noise of the input buffer, and (iii) the voltage noise contributed by subsequent amplifiers in the signal path. Current noise from subsequent amplifiers is typically negligible because their inputs are connected to low-impedance nodes. Similarly, thermal noise generated by components in the subsequent signal path typically makes a negligible contribution to the total noise because the relevant nodes have low impedance.

\subsection{Component-level design considerations}
\begin{figure}[b]
	\centering
	\includegraphics[width=\columnwidth]{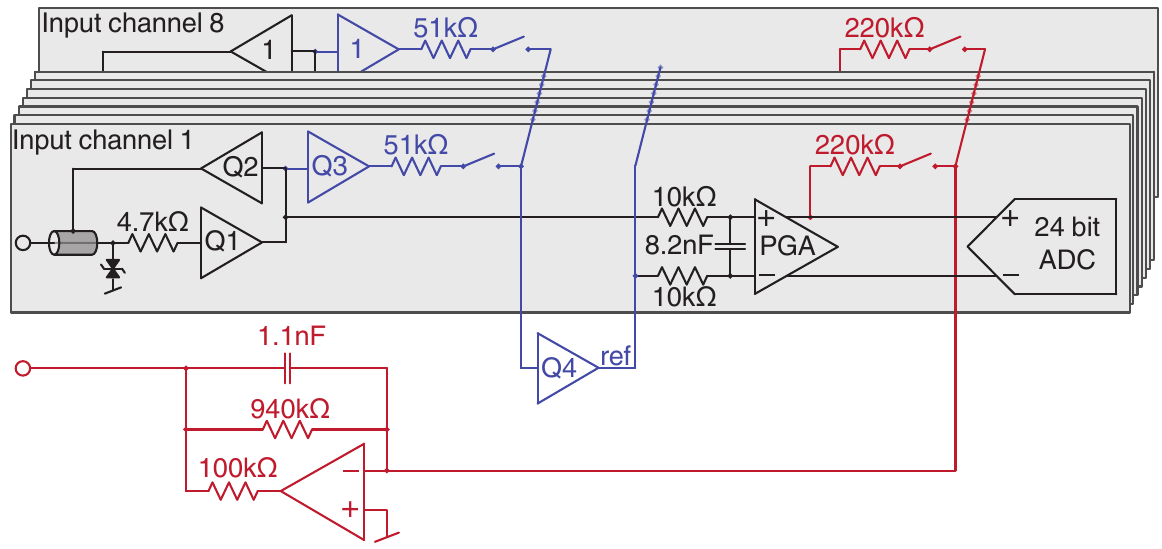}
	\caption{Design of the EEG front-end, showing the electrode inputs on the left, followed by ESD protection, the input buffer, active shielding buffer, reference configuration circuit (blue), differential filter, programmable gain amplifier (PGA), common-mode feedback circuit (red), and finally analog-to-digital converter (ADC).}
	\label{fig:AnalogFrontEndDesign}
\end{figure}

Based on the design considerations described above, the front-end was designed to achieve high input impedance, low noise, high CMRR, and active shielding of electrode cables. The design was implemented using commercially available components, with careful attention to component selection to ensure optimal performance. 
Fig. \ref{fig:AnalogFrontEndDesign} shows a sketch of the 8-channel EEG front-end design, with the electrode inputs on the left, followed by ESD protection, input buffer (Q1 for channel 1), shield buffer (Q2 for channel 1) connected to the shield of the electrode cable, configurable reference (blue), and the diffential filter, followed by a programmable gain amplifier (PGA) and finally the ADC and configurable common-mode feedback (red) connected to an electrode. The full schematic is available at \href{https://www.ece.au.dk/eeg-front-end}{www.ece.au.dk/eeg-front-end} and in the supplemental material.

The ESD protection circuit consists of a polymeric electrostatic discharge suppressor (AXGD10402, Littelfuse) and a \SI{4.7}{\kilo\ohm} resistor. The suppressor was chosen for its low parasitic capacitance (\SI{0.04}{\pico\farad}), minimally influencing the input impedance. The input buffer and the other buffers in the circuit were implemented with the AD8244 quad buffer (Analog Devices, USA) which has a precise unity-gain (error=\SI{0.05}{\percent}), high input impedance (\SI{10}{\tera\ohm}$\parallel$\SI{4}{\pico\farad}), low current noise (\SI{0.8}{\femto\ampere\per\sqrt{\hertz}}) and low bias current (\SI{0.5}{\pico\ampere}), making it well suited for DC-coupled amplification of high-impedance sources, such as dry-contact electrodes.

All channels share the same reference, created as an average of the channels, with selective channel inclusion using analog switches, as highlighted in blue in Fig. \ref{fig:AnalogFrontEndDesign}. 
Each channel is connected to a network of equal-valued resistors through a buffer (Q3 for channel 1), forming an averaging node. Digitally controlled analog switches include or exclude individual channels from the average. The resulting average potential is buffered by Q4 and applied to the negative input of the differential filter and PGA stage. With the averaging network decoupled by Q3, the only load on Q1 is the differential filter and the PGA stage.
The analog switches were implemented with the ADG612 (Analog Devices, USA), digitally controlled by a port extender (MCP23S09, Microchip Technology, USA) through a first-order low-pass filter to reduce transients when channels are switched in and out of the average reference.

The reference signal and the buffered input signal are filtered by a differential low-pass filter, with a corner frequency of $(2\pi\cdot \SI{8.2}{\nano\farad}\cdot 2 \cdot\SI{10}{\kilo\ohm})^{-1}=\SI{970}{\hertz}$. The output of the filter is interfacing a programmable gain amplifier (PGA) allowing application specific amplification of the signal before being digitized by a 24-bit delta-sigma ADC. The PGA and ADC were implemented with the ADS1299 (Texas Instruments, USA), chosen for its superior specifications for EEG measurements, including a high CMRR and low voltage noise. The analog circuitry preceding the ADS1299 is required to make the front-end suitable for dry-contact electrodes and to provide a flexible reference configuration; neither can be achieved with the ADS1299 alone. The PGA provides an adjustable input range from $\pm$\SI{94}{\milli\volt} to $\pm$\SI{2.25}{\volt}, allowing the 24-bit resolution of the ADC to be fully utilized for the target application.
The common-mode signal is estimated by averaging the PGA outputs. The positive outputs are summed by an inverting amplifier through \SI{220}{\kilo\ohm} input resistors, while the feedback network establishes a low-pass corner at $(2\pi\cdot \SI{1.1}{\nano\farad}\cdot\SI{940}{\kilo\ohm})^{-1}=\SI{154}{\hertz}$. Analog switches enable selective inclusion of channels in the common-mode estimate (red, Fig. \ref{fig:AnalogFrontEndDesign}). The switch network and summing amplifier were integrated within the ADS1299, whereas the feedback impedance was implemented externally.
The resistors in the common-mode feedback circuit and the ESD protection were chosen to comply with IEC 60601-1 \cite{IEC60601-1}.

For characterization of the front-end, a SAME54 microcontroller (Microchip Technology, USA) was used to control the analog switches, read data from the ADC, and store them on an SD card. The microcontroller was supplied with \SI{3}{\volt}, which was also used for the digital supply of the ADS1299. The analog supply for the EEG front-end was \SI{5}{\volt}, stabilized with a low noise linear regulator (LT3042, Analog Devices, USA). All characterization measurements were performed on battery power to mitigate interference from external noise sources.

\subsection{PCB implementation}
\begin{figure}[tb]
	\centering
	\includegraphics[width=\columnwidth]{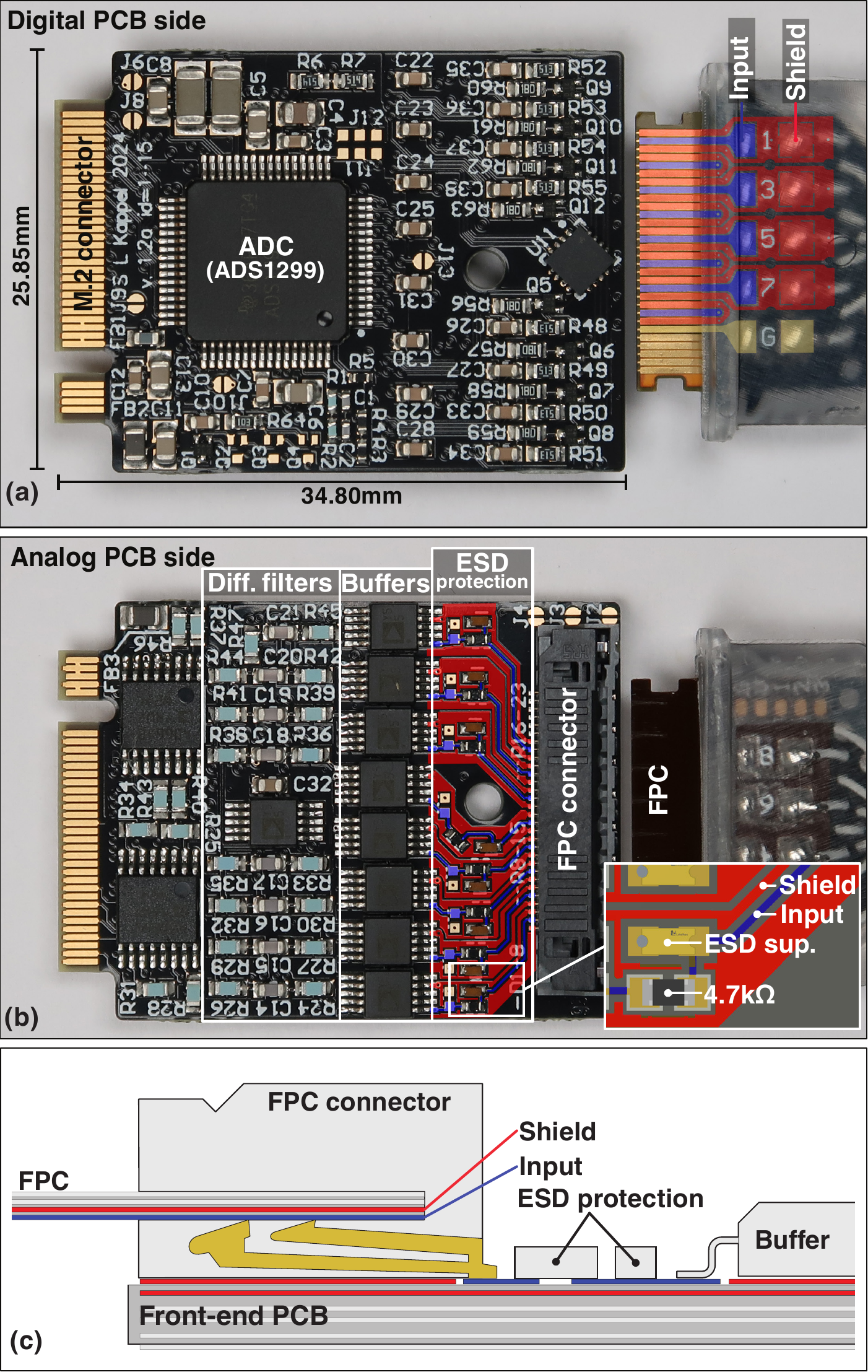}
	\caption{PCB and FPC of the 8-channel EEG front-end. (a) The digital side of the PCB with the overmoulded FPC to the right. The input (blue) and shield (red) traces are highlighted on the FPC. (b) The analog side of the PCB, indicating the component regions: differential filter, buffers, and ESD protection. The input (blue) and shield (red) traces of the ESD region are highlighted. (c) The FPC connector with a double-pin interface to the bottom side of the PCB, providing optimal shielding (red) of the signal (blue) both above and below the connector pins.}
	\label{fig:PCBimplementation}
\end{figure}
The EEG front-end was implemented on a printed circuit board (PCB) with 6 layers, a thickness of \SI{0.8}{\milli\meter}, and dimensions of \SI{34.8}{\milli\meter} x \SI{25.85}{\milli\meter}, designed in Altium Designer (Altium Limited, Australia). PCB layers and comprehensive production details are given in the supplemental material.

The PCB had an M.2 edge connector for interfacing with other hardware, as shown in Fig. \ref{fig:PCBimplementation}(a)/(b). The PCB layout was designed with analog circuitry on one side and digital circuitry on the other side, to minimize digital interference in the analog signal chain.  To obtain optimal shielding of the electrode signal, the active shield was carefully routed from the buffer to the electrode connector, as shown in Fig. \ref{fig:PCBimplementation}(b), where red indicates active shielding and blue the electrode signal. The electrode connector was an FH63S-30S (Hirose, Japan) flex PCB connector with double pins towards the PCB, as shown in Fig. \ref{fig:PCBimplementation}(c). This allowed for optimal shielding and durability, with active shielding both above and below the connector pins as highlighted with red in Fig. \ref{fig:PCBimplementation}(c). A flexible printed circuit (FPC) was designed to interface with the FPC connector. This FPC was shielded on the backside of each pin, with active shielding maintained all the way to the coaxial connection point, as shown in Fig. \ref{fig:PCBimplementation}(a). Finally, the FPC was encapsulated in a stiffener and overmoulded with silicone to protect against dirt, moisture, and mechanical stress, as shown in Fig. \ref{fig:PCBimplementation}(a)/(b).
Solder jumpers on the PCB enabled the reference signal and common-mode estimate to be shared across multiple boards. When shorted, the selected signals are routed to the M.2 edge connector for distribution among interconnected boards.

\section{Performance Characterization}
\label{sec:performance_characterization}
The performance characterization of the EEG front-end comprised measurements of the effect of active shielding, the CMRR, the input impedance (estimated from the CMRR measurements), and the noise, as well as EEG recordings of an auditory steady-state response. The experimental setups for the measurements are described in the following sections, with pictures of the setups available in the supplemental material.

\subsection{Active shielding}
\label{subsec:methods_active_shielding}
\begin{figure}[bt]
	\centering
	\includegraphics[width=1\columnwidth]{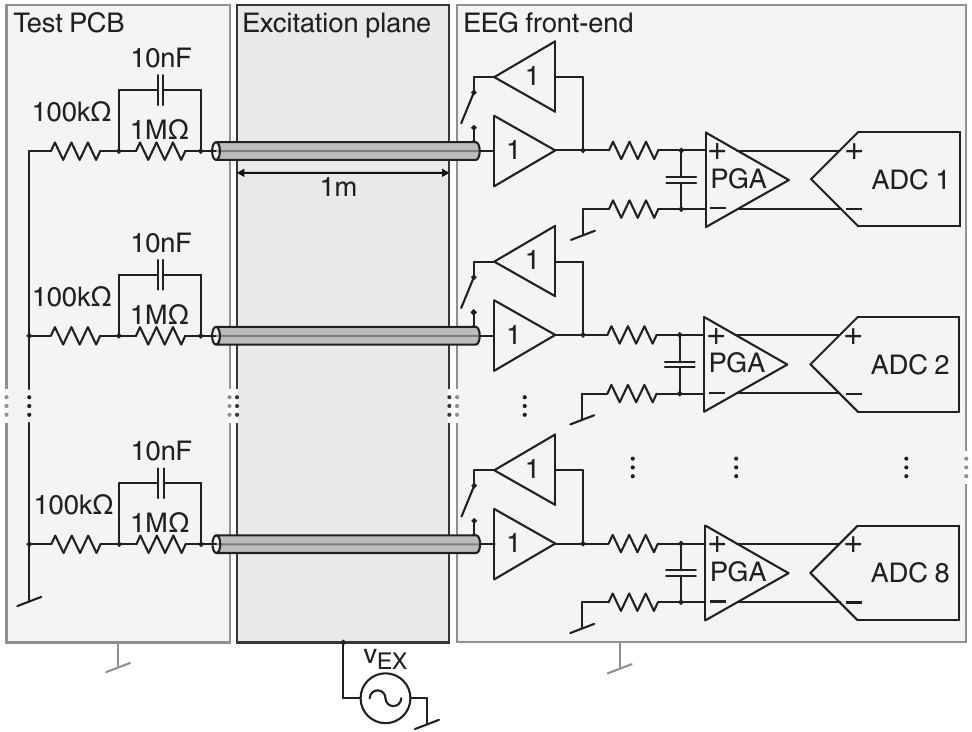}
	\caption{Experimental setup for characterizing the effect of active shielding. An electrode model composed of a resistor and capacitor in parallel, and a resistor in series, was implemented on a test PCB. A coaxial cable of approximately \SI{1}{\meter} connected the electrode model to the EEG front-end input. Shielding planes connected to the analog ground were implemented around the test PCB and EEG front-end to ensure that the excitation signal primarily coupled to the coaxial cable. The shield of the coaxial cable could be connected or disconnected from the active shield output of the EEG front-end, to allow characterization of the effect of active shielding.}
	\label{fig:MeasSetup_ActiveShielding}
\end{figure}

The effect of the active shielding was evaluated by measuring the capacitive coupling of an excitation signal to the electrode wires, with the setup sketched in \mbox{Fig. \ref{fig:MeasSetup_ActiveShielding}}. A model of the dry-contact electrode-skin interface was implemented as a \SI{1}{\mega\ohm} resistor in parallel with a \SI{10}{\nano\farad} capacitor, connected in series with a \SI{100}{\kilo\ohm} resistor. This circuit was implemented for all 8 channels on a test board to allow proper guarding of the implementation. The test board was connected to the electrode inputs of the EEG front-end using coaxial cables with a length of approximately \SI{1}{\meter}, placed above the excitation plane at a distance of approximately \SI{5.5}{\milli\meter}. Shielding planes, connected to the analog ground of the front-end (\SI{2.25}{\volt}), were implemented around the test board and front-end circuit to ensure that the excitation signal primarily coupled to the coaxial cables.
The shield of the coaxial cables could be connected or disconnected from the active shield output of the EEG front-end. In each measurement, the shield was connected for four channels and disconnected for the other four.
Two measurements, with the configuration swapped, were performed for each EEG front-end PCB, so that every channel was characterized both with and without active shielding.

An excitation signal, $v_\mathrm{EX}$, was applied to the excitation plane, and the resulting signal at the electrode inputs of the EEG front-end was measured. The coupling of the excitation signal to the electrode inputs was calculated as the ratio between the measured signal and the excitation signal at each excitation frequency.
In the practical setup, $v_\mathrm{EX}$ was generated using a waveform generator (Keysight 33500B, Keysight Technologies, USA). The excitation signal was a sum of 37 sinusoids with frequencies logarithmically distributed from \SI{0.1}{\hertz} to \SI{1}{\kilo\hertz}, each with an amplitude of \SI{1}{\volt} peak-to-peak, generated at a sampling rate of \SI{50}{\kilo\hertz}. The phases of the sinusoids were distributed between 0 and 2$\pi$ across frequencies to minimize the crest factor, allowing a high per-component amplitude, and thus a high SNR, without saturating the waveform generator or EEG front-end.

\subsection{Common-mode rejection ratio}
\label{subsec:methods_cmrr}
\begin{figure}[bt]
	\centering
	\includegraphics[width=1\columnwidth]{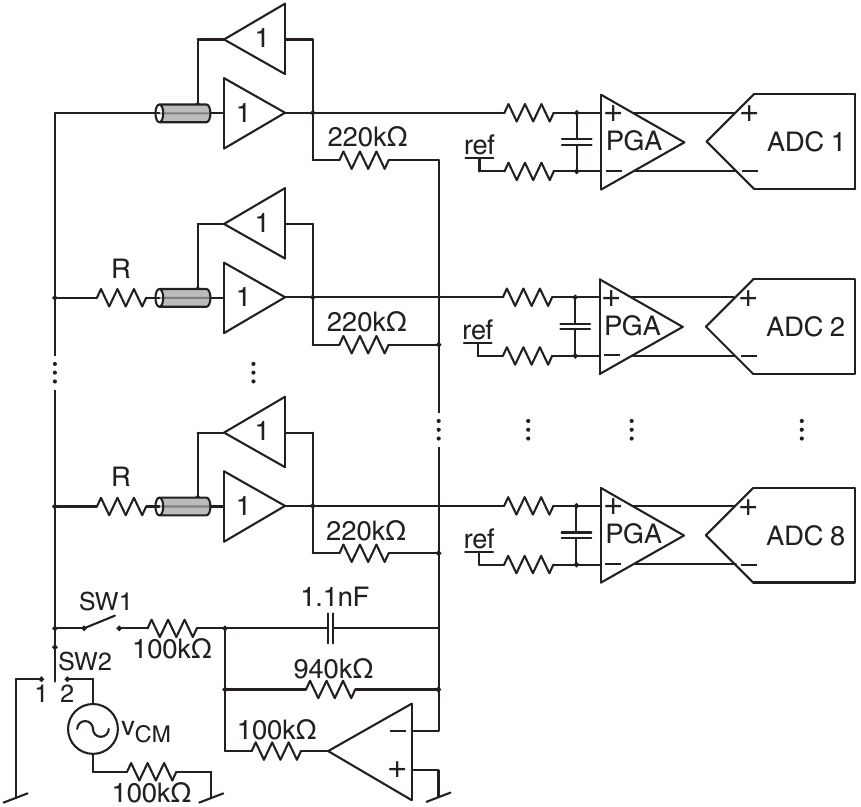}
	\caption{Experimental setup for CMRR and noise measurements. The setup configuration is controlled with switches SW1 and SW2. For CMRR measurements SW2 was in position 2, and for noise measurements SW2 was in position 1 and SW1 was open. CMRR measurements were performed both with and without the common-mode feedback circuit connected, corresponding to SW1 closed and open, respectively.}
	\label{fig:MeasSetup_CMRR}
\end{figure}
The CMRR was measured using the experimental setup illustrated in \mbox{Fig. \ref{fig:MeasSetup_CMRR}}, with SW2 in position 2. To separate the contribution of electrode impedance mismatch (block 1 in \mbox{Fig. \ref{fig:design_analysis_cmrr}}) from the remaining contributions (blocks 2\! --\! 4 in \mbox{Fig. \ref{fig:design_analysis_cmrr}}), a source-impedance imbalance was intentionally introduced by connecting the waveform generator directly to the first input channel, while channels 2 to 8 were connected through a resistor (R). The signal from channel 1 was used as the reference input for the differential ADCs of all eight channels. Consequently, the recordings from channels 2 to 8 represent the respective input signals relative to channel 1.
In the practical setup, $v_\mathrm{CM}$ was generated using the same waveform generator and excitation signal as for characterization of the active shielding in Section \ref{subsec:methods_active_shielding}, but with a sinusoidal amplitude of \SI{100}{\milli\volt} peak-to-peak and the ground of the signal generator connected to the analog ground of the EEG front-end through a \SI{100}{\kilo\ohm} resistor, as shown in Fig. \ref{fig:MeasSetup_CMRR}.
The common-mode gain for channels 2 to 8 was calculated as the ratio between the measured signal and the excitation signal at each frequency.

The differential-mode gain was measured by connecting the waveform generator between channel 1 and channels 2 to 8, with the same resistor configurations and excitation signal, but with the sinusoidal amplitude of the excitation signal reduced to \SI{50}{\milli\volt} peak-to-peak.

The CMRR was calculated as the ratio between the differential-mode gain, $A_{\mathrm{DM}}(f)$, and the common-mode gain, $A_{\mathrm{CM}}(f)$, as given by
\begin{equation}
	\mathrm{CMRR}(f) = \frac{A_{\mathrm{DM}}(f)}{A_{\mathrm{CM}}(f)}
	\label{eq:CMRR}
\end{equation}
The grand-average CMRR was calculated as the differential-mode gain averaged across channels and PCBs, divided by the common-mode gain averaged in the same way. To quantify the effect of the common-mode feedback circuit, the CMRR was measured both with and without the common-mode feedback circuit connected, corresponding to SW1 closed and open, respectively.

\subsection{Input impedance}
\label{subsec:methods_inputZ}
An imbalance in electrode impedances results in part of the common-mode signal being converted into a differential-mode signal at the inputs of the differential amplifier stage. This occurs because the electrode and amplifier input impedances form voltage dividers, such that differences in impedances result in different voltage divisions \cite{Degen2011portableDevices,Kappel2022elec}. If the amplifier input impedance is much higher than the electrode impedance, the resulting differential-mode voltage can be approximated as
\begin{equation}
v_{\mathrm{DM}}(f) \approx v_{\mathrm{CM}}(f)\frac{\Delta Z_{\mathrm{E}}(f)}{Z_{\mathrm{in}}(f)},
\label{eq:InputZ}
\end{equation}

where $v_{\mathrm{DM}}(f)$ is the resulting differential-mode voltage at frequency $f$, $v_{\mathrm{CM}}(f)$ is the applied common-mode voltage, $\Delta Z_{\mathrm{E}}(f)$ is the difference between the electrode impedances, and $Z_{\mathrm{in}}(f)$ is the amplifier input impedance.

If the CMRR in Eq. \eqref{eq:CMRR} is dominated by the contribution from electrode impedance imbalance, the amplifier input impedance can be estimated from the above relationship as $Z_{\mathrm{in}}(f) \approx \mathrm{CMRR}(f)\cdot \Delta Z_{\mathrm{E}}(f)$. For the experimental setup, where the impedance imbalance is introduced using a resistor, $R$, this simplifies to $Z_{\mathrm{in}}(f) \approx \mathrm{CMRR}(f)\cdot R$.

\subsection{Noise}
\label{subsec:methods_noise}
The total noise of the front-end was measured with the setup shown in Fig. \ref{fig:MeasSetup_CMRR}, with SW1 open, SW2 in position 1, and for different values of R, to quantify the voltage- and current-noise contributions.

Assuming that the voltage and current noise contributions are uncorrelated, the total noise at the input can be expressed as
$v_{\mathrm{total}}^2 = v_{\mathrm{noise}}^2 + (R\cdot i_{\mathrm{noise}})^2$, where $v_{\mathrm{noise}}$ denote the input-referred voltage noise, and $i_{\mathrm{noise}}$ the current noise of the input buffer. Thus, for sufficiently low values of R, the total noise is dominated by the voltage noise contribution, whereas for sufficiently high values of R, the contribution from the current noise dominates. To separate and estimate the two noise contributions, the total noise was measured with R values of \SI{0}{\ohm}, \SI{1}{\mega\ohm}, and \SI{1}{\giga\ohm}. For R=\SI{0}{\ohm}, measurements were performed with PGA gains of G=8 and G=24, to quantify how the noise scales with gain. Measurements with R=\SI{1}{\mega\ohm} and R=\SI{1}{\giga\ohm} were only performed with gain G=24.
For all measurements, channel 1 was connected directly to the analog ground of the front-end, and was thereby used as the reference channel. The noise power spectrum was calculated for channels 2 to 8 and averaged across channels and PCBs. All recordings were performed in a shielded box, as shown in the supplemental material, to minimize interference from external noise sources.
In addition to the circuit-related voltage and current noise, the thermal noise of the resistor R contributes to the total noise, with an amplitude spectral density of $\sqrt{4kTR}$, where $k$ is Boltzmann's constant, $T$ is the absolute temperature in kelvin, and $R$ is the resistor value in \SI{}{\ohm}.

\subsection{Physiological validation: Dry-contact EEG recording}
\label{subsec:methods_assr}
To demonstrate the performance of the front-end in an electrophysiological recording setting, EEG was recorded from 50 participants\footnote{The study was approved by the local ethics committee (approval no. 2024-0770509), and written informed consent was obtained from all participants.}.

Participants were seated comfortably in a chair in a laboratory. Ear-EEG was recorded using four dry-contact Ag/AgCl electrodes in each ear \cite{Kappel2018dry}. Auditory stimulation was delivered through insert earphones (ER-1, Etymotic Research, USA) coupled to the ear-EEG earpieces via sound tubes. The auditory stimulus consisted of CE-chirps presented at a repetition rate of \SI{40}{\hertz} for \SI{5}{\minute} to elicit a 40-Hz auditory steady-state response (ASSR) \cite{Elberling2007}. The stimulus was generated using a sound card (Fireface UCX, RME Audio, Germany).
A trigger signal was sent from the sound card every 10 seconds, and recorded together with the EEG data, to allow synchronization of the EEG recordings with the auditory stimulus \cite{Kappel2025tempsync}. 

The recordings were bandpass filtered between \SI{2}{\hertz} and \SI{100}{\hertz}, followed by a \SI{50}{\hertz} notch filter to suppress power-line noise. The bandpass filter was an FIR filter implemented with the pop\_eegfiltnew function in EEGLAB \cite{Delorme2004}, and the notch filter was a second-order IIR filter implemented with the iirnotch function in MATLAB 2023b (MathWorks, USA). After filtering, the data were divided into 1-second epochs, aligned to the triggers, to enable coherent averaging of the steady-state response. The 240 epochs with the lowest root mean square (RMS) amplitude were selected, and the ASSR was extracted with the cross-validation method described by Kappel et al. \cite{Kappel2018dry}, using 50 cross-validation repetitions. The SNR was calculated as the ratio between the signal power at \SI{40}{\hertz} and the average noise power in the frequency range from 35 to 45 Hz, excluding the response frequency at \SI{40}{\hertz}.

\section{Results}
\label{sec:results}
The electrical characterization was based on measurements with 10 PCBs, corresponding to 80 unique channels. All PCBs were manufactured in the same batch in an industrial production facility (Styromatic A/S, Aarhus, Denmark). All components were mounted with automatic pick-and-place equipment, soldered in an industrial reflow oven, and washed to remove flux and other residues. The production is therefore reproducible, and the evaluation is representative of the front-end as manufactured.
All measurements were performed at a sampling rate of \SI{2}{\kilo\hertz} and a PGA gain of \SI{1}{}, unless otherwise stated. At this sampling rate, the current draw from the supplies was \SI{1.56}{\milli\ampere} (std=\SI{0.006}{\milli\ampere}) from the \SI{3.0}{\volt} supply and \SI{13.6}{\milli\ampere} (std=\SI{0.001}{\milli\ampere}) from the \SI{5.0}{\volt} supply, corresponding to a total power consumption of \SI{72.9}{\milli\watt}.
\vspace{-0.5em}
\subsection{Active shielding}
\label{subsec:results_active_shielding}
\begin{figure}[!b]
	\centering
	\includegraphics[width=\columnwidth]{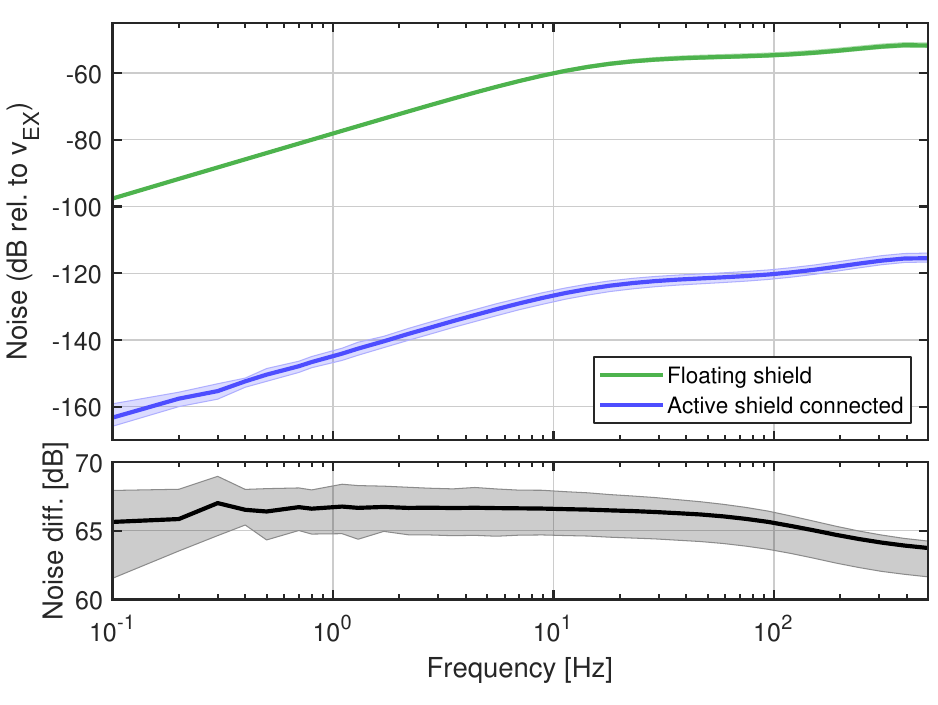}
	\caption{Effect of active shielding on noise coupling to the electrode cable. The solid lines are grand averages of 16 channels, and the shaded areas denote the interquartile range (25th to 75th percentiles). The top panel shows the measured noise level in dB relative to the excitation signal, and the bottom panel shows the difference between the two conditions, corresponding to the suppression due to active shielding.}
	\label{fig:results_active_shielding}
\end{figure}
The capacitive coupling to the input of the signal path is shown in Fig. \ref{fig:results_active_shielding} for a floating shield and an actively driven shield. The resulting suppression due to active shielding, quantified as the difference between the two conditions, ranges from \SIrange{64}{67}{\decibel}. The narrow interquartile range indicates that the effect of the active shield was consistent across frequencies, channels, and PCBs.
Measurements of the effect of active shielding were performed for two PCBs, with two recordings for each PCB, resulting in 16 measurements of channels with active shield, and 16 measurements with a floating shield. Each recording had a duration \SI{22}{\hour} to obtain a sufficiently high SNR.

\subsection{Common-mode rejection}
\label{subsec:results_cmrr}
\begin{figure}[tb]
	\centering
	\includegraphics[width=\columnwidth]{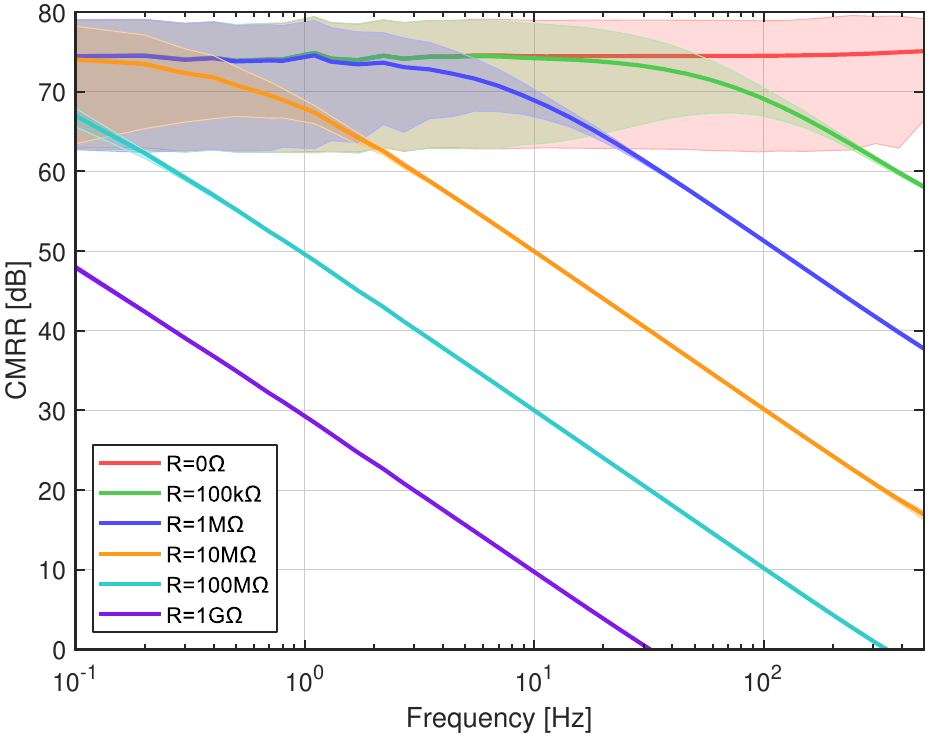}
	\caption{CMRR as a function of frequency for different resistor values. The solid lines show the grand average across 70 channels, and the shaded areas denote the interquartile range (25th to 75th percentiles).}
	\label{fig:results_cmrr}
\end{figure}
\begin{figure}[tb]
	\centering
	\includegraphics[width=\columnwidth]{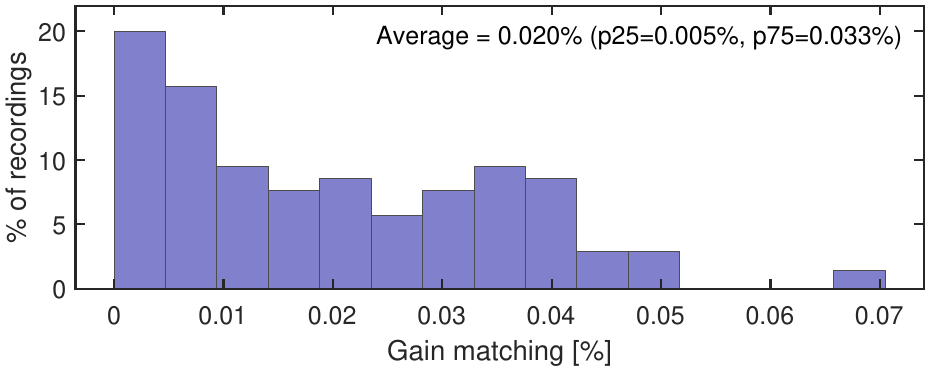}
	\caption{Gain matching, calculated from the CMRR measurements from 0.1 to 1 Hz for resistor values of R=\{\SI{0}{\ohm}, \SI{100}{\kilo\ohm}, \SI{1}{\mega\ohm}\}, corresponding to 210 measurements (70 channels × 3 resistor values).}
	\label{fig:results_gain_matching}
\end{figure}
The CMRR was characterized for R = \{\SI{0}{\ohm}, \SI{100}{\kilo\ohm}, \SI{1}{\mega\ohm}, \SI{10}{\mega\ohm}, \SI{100}{\mega\ohm}, \SI{1}{\giga\ohm}\} over the frequency range \SIrange{0.1}{500}{\hertz}, as shown in Fig.~\ref{fig:results_cmrr}. For R = \SI{1}{\mega\ohm}, the CMRR exhibits a low-frequency plateau of about \SI{74}{\decibel}, followed by a low-pass characteristic with a corner frequency of about \SI{10}{\hertz}. The same low-pass behavior, with a slope of \SI{-20}{\decibel/decade} above the corner frequency, is observed for all nonzero values of R. The corner frequency is inversely proportional to the impedance imbalance: relative to R = \SI{1}{\mega\ohm}, it shifts down by one decade at R = \SI{10}{\mega\ohm} and up by one decade at R = \SI{100}{\kilo\ohm}. For R = \SI{100}{\mega\ohm} and \SI{1}{\giga\ohm}, the corner frequency lies below the measured range, so only the roll-off is visible.

Without impedance imbalance (R = \SI{0}{\ohm}), the CMRR remains approximately constant at \SI{74}{\decibel} over the measured frequency range. 

This upper bound on the CMRR is attributed to gain mismatch in subsequent stages of the signal path, as described in Section \ref{subsec:design_commonmode_rejection}. Assuming that this mismatch originates from the input buffers (stage 2 in Fig. \ref{fig:design_analysis_cmrr}), the corresponding gain mismatch between two channels can be estimated from the measured CMRR. Across R=$\{\SI{0}{\ohm},\SI{100}{\kilo\ohm},\SI{1}{\mega\ohm}\}$, the mean CMRR is \SI{74.2}{\decibel} (p25=\SI{69.6}{\decibel}, p75=\SI{85.8}{\decibel}) from \SI{0.1}{} to \SI{1.0}{\hertz} corresponding to a gain mismatch of \SI{0.020}{\percent} (p25=\SI{0.005}{\percent}, p75=\SI{0.033}{\percent}) between the channels. The distribution of the gain mismatch is shown in Fig. \ref{fig:results_gain_matching}.

\begin{figure}[htb]
	\centering
	\includegraphics[width=\columnwidth]{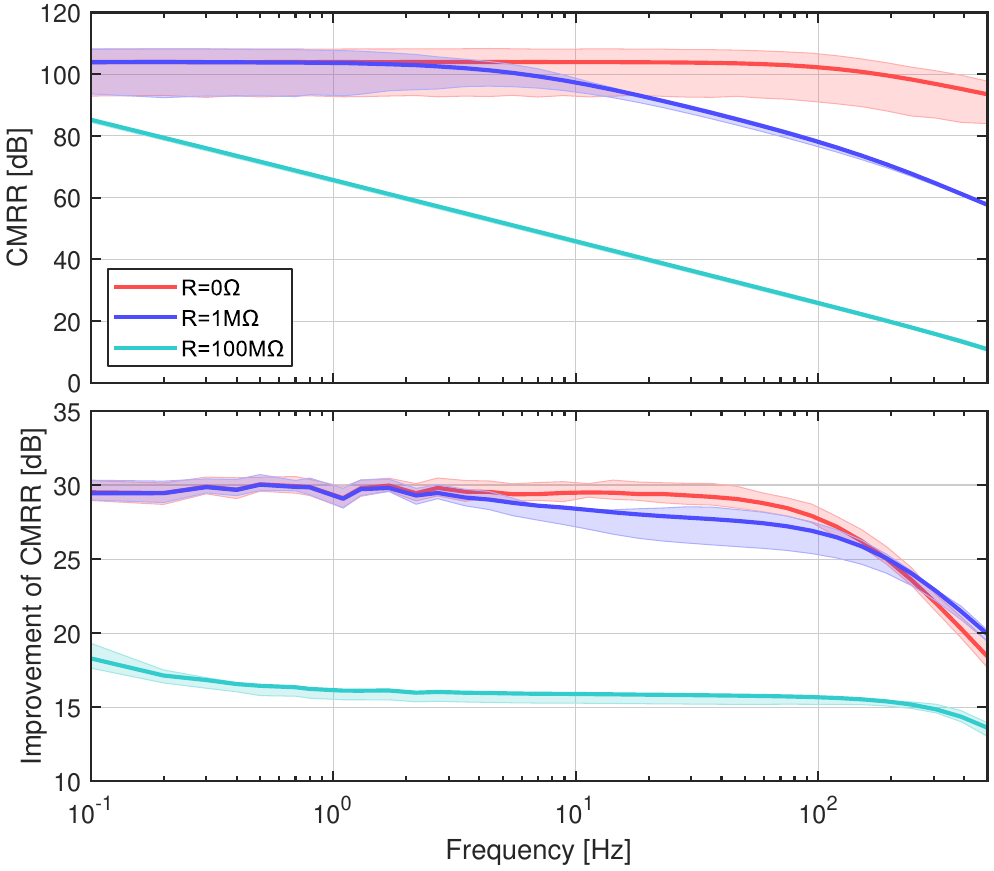}
	\caption{The top panel shows the total CMRR with common-mode feedback enabled, and the bottom panel shows the CMRR improvement attributable to the common-mode feedback circuit for resistor values of R=\{\SI{0}{\ohm}, \SI{1}{\mega\ohm}, \SI{100}{\mega\ohm}\}. The shaded areas denote the interquartile range (25th to 75th percentiles).}
	\label{fig:results_cmrr_drl_diff}
\end{figure}

Fig. \ref{fig:results_cmrr_drl_diff} shows the CMRR with common-mode feedback activated, with the total CMRR in the top panel and the improvement in the bottom panel for resistor values of R=\{\SI{0}{\ohm}, \SI{1}{\mega\ohm}, \SI{100}{\mega\ohm}\}. For R=\SI{0}{\ohm} and R=\SI{1}{\mega\ohm}, the average CMRR is \SI{104}{\decibel} at frequencies below \SI{1}{\hertz}, corresponding to an improvement of \SI{30}{\decibel}. The CMRR at \SI{10}{\hertz} is \SI{104}{\decibel} for R=\SI{0}{\ohm} and \SI{97.3}{\decibel} for R=\SI{1}{\mega\ohm}, with the improvement almost fully retained. Above \SI{100}{\hertz}, the improvement decreases.
To illustrate the reduced effectiveness of the common-mode feedback at very high impedance imbalances, the CMRR improvement for R = \SI{100}{\mega\ohm} is also shown. At this impedance imbalance, the CMRR improvement is reduced to approximately \SI{16}{\decibel}.

\subsection{Input impedance}
\label{subsec:results_inputZ}
\begin{figure}[!htb]
	\centering
	\includegraphics[width=\columnwidth]{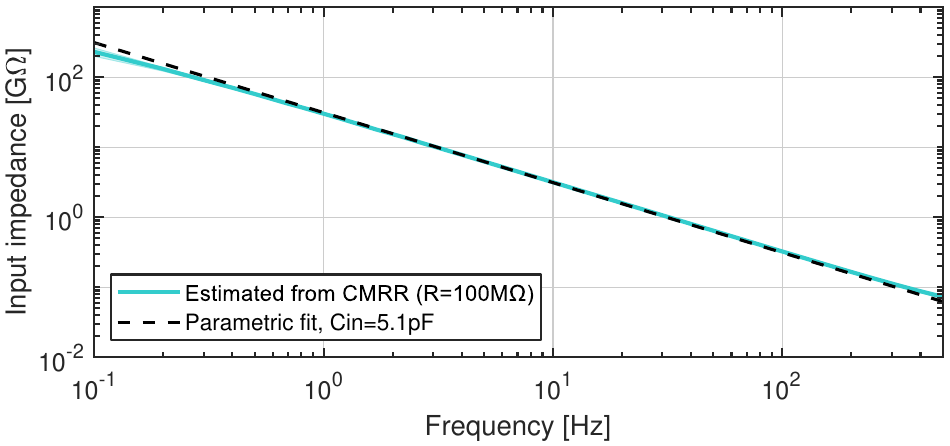}
	\caption{Input impedance as a function of frequency, calculated from the CMRR with a \SI{100}{\mega\ohm} impedance mismatch. The shaded area denotes the interquartile range (25th to 75th percentiles). The dashed line shows a parametric fit with a capacitive model.}
	\label{fig:results_inputZ}
\end{figure}

When the CMRR is dominated by impedance imbalance (stage 1 in Fig.~\ref{fig:design_analysis_cmrr}), the input impedance can be estimated from the CMRR using Eq.~\eqref{eq:InputZ}. The input impedance of the EEG front-end was estimated from the measurements with R=\SI{100}{\mega\ohm}, as this was the only resistor value for which the CMRR was dominated by the impedance imbalance over the entire measured frequency range. For lower resistor values, buffer gain mismatch dominates the CMRR at low frequencies, which would invalidate the estimate, and for R=\SI{1}{\giga\ohm}, the CMRR falls below \SI{0}{\decibel} above \SI{30}{\hertz}. Fig.~\ref{fig:results_inputZ} shows the resulting input impedance, which is \SI{231}{\giga\ohm} at \SI{0.1}{\hertz} and \SI{3.19}{\giga\ohm} at \SI{10}{\hertz}.

The measured input impedance shows a clearly capacitive behavior, with no observable corner frequency within the measured range. Only the capacitive component of the input impedance could therefore be estimated, and a purely capacitive model, $Z=1/(j\omega C)$, was fitted to the data in Fig. \ref{fig:results_inputZ}, resulting in an estimated input capacitance of \SI{5.1}{\pico\farad}. The absence of a corner frequency implies that the resistive component exceeds \SI{231}{\giga\ohm}.

\subsection{Noise}
\label{subsec:results_noise}

\begin{figure}[b]
	\centering
	\includegraphics[width=\columnwidth]{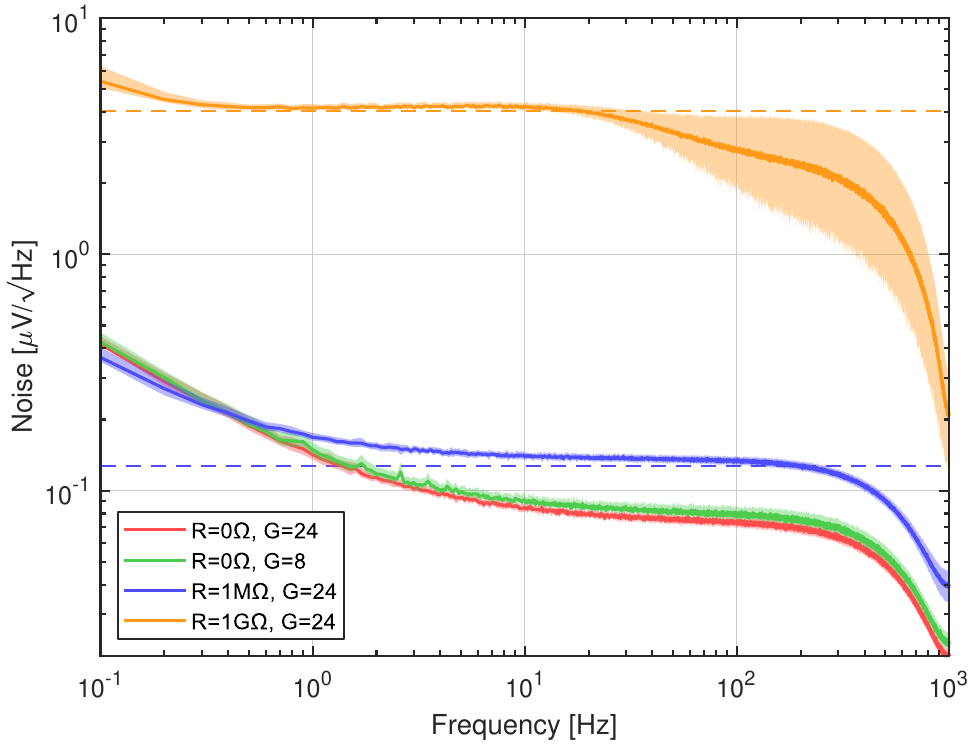}
	\caption{Input-referred noise amplitude spectral densities for different resistor values, R, and gains, G, as a function of frequency. The solid lines are grand averages of 70 channels, and the shaded areas denote the interquartile range (25th to 75th percentiles). Dashed lines indicate the theoretical thermal noise at a temperature of \SI{295}{\kelvin} for the corresponding resistor value, color-coded as in the legend.}
	\label{fig:results_noise}
\end{figure}

The input-referred noise was characterized for resistor values of R = \{\SI{0}{\ohm}, \SI{1}{\mega\ohm}, \SI{1}{\giga\ohm}\}. The corresponding noise amplitude spectral densities are shown in Fig.~\ref{fig:results_noise}.
The dashed lines in the plot indicate the corresponding theoretical thermal noise contributions for R=\SI{1}{\mega\ohm} and R=\SI{1}{\giga\ohm}, calculated as described in Section \ref{subsec:methods_noise}. For R = \SI{1}{\mega\ohm}, the measured noise is close to the theoretical thermal noise level over the frequency range from approximately \SIrange{1}{200}{\hertz}. Below \SI{1}{\hertz}, the noise exhibits 1/f characteristics, whereas above \SI{200}{\hertz} it rolls off below the theoretical thermal noise level. For R=\SI{1}{\giga\ohm}, the measured noise is close to the theoretical thermal noise level from approximately \SIrange{0.2}{20}{\hertz}. Below \SI{0.2}{\hertz}, the noise appears to exhibit 1/f characteristics, while above \SI{20}{\hertz} it rolls off below the theoretical thermal noise level. For R = \SI{0}{\ohm}, the noise exhibits 1/f characteristics below \SI{2}{\hertz}, and an approximately flat characteristic of around \SI{0.07}{\micro\volt\per\sqrt{\hertz}} in the frequency range of approximately \SIrange{10}{200}{\hertz}, and a steep roll-off above \SI{200}{\hertz}. Measurements were performed with gains of 8 and 24, for R = \SI{0}{\ohm}. The noise spectral densities are similar for both gain settings, with a slightly higher noise level for the gain of 8. The RMS noise is specified for different frequency ranges and resistor values in Table \ref{tab:RMS_noise}. 

\begin{table}[h]
\centering
\caption{Grand average noise in \SI{}{\micro\volt}$_\mathrm{rms}$ for different frequency ranges and values of R and gain, G.}
\setlength{\tabcolsep}{3.3pt} 
\begin{tabular}{|l|c|c|c|c|}
\hline
Freq. [Hz] & R=0$\Omega$, G=24 & R=0$\Omega$, G=8 & R=1M$\Omega$, G=24 & R=1G$\Omega$, G=24 \\
\hline\hline
0.1-10 & $0.36 \pm 0.03$ & $0.37 \pm 0.03$ & $0.48 \pm 0.01$ & $13.32 \pm 0.61$  \\
0.1-70 & $0.70 \pm 0.03$ & $0.74 \pm 0.05$ & $1.16 \pm 0.01$ & $30.63 \pm 3.54$  \\
0.1-100 & $0.81 \pm 0.03$ & $0.86 \pm 0.06$ & $1.38 \pm 0.01$ & $34.46 \pm 5.52$  \\
\hline
\hline
\end{tabular}
\setlength{\tabcolsep}{\defaultcolsep} 
\label{tab:RMS_noise}
\end{table}

\subsection{Experimental study with dry-contact ear-EEG}
\label{subsec:results_assr}
\begin{figure}[!htb]
	\centering
	\includegraphics[width=\columnwidth]{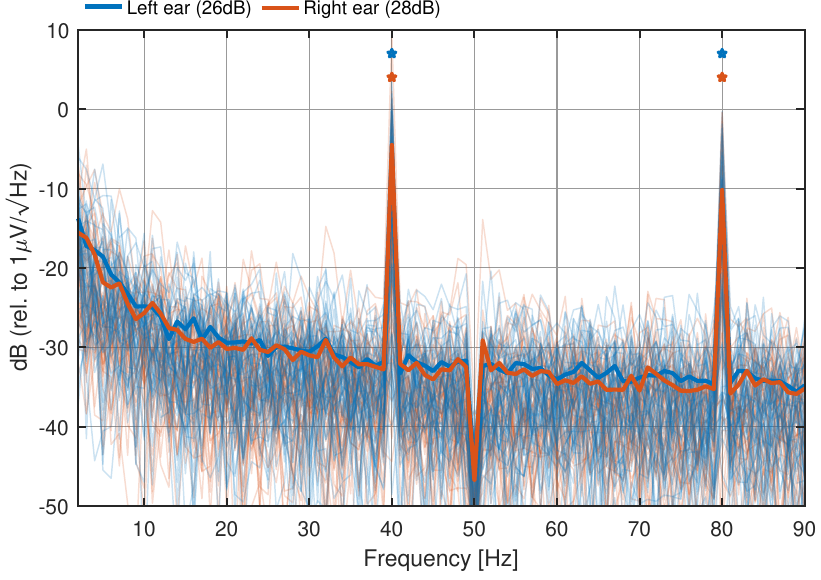}
	\caption{ASSR amplitude spectra, for the left and right ear electrodes, respectively.  Thick lines show the grand average, and thin lines show individual subjects. The legend gives the SNR at the fundament frequency (\SI{40}{\hertz}), and star markers indicate statistically significant responses \mbox{(F-test, p$<$0.05) at \SI{40}{\hertz} and \SI{80}{\hertz}}.}
	\label{fig:results_assr}
\end{figure}

Fig. \ref{fig:results_assr} shows the grand average ASSR amplitude spectra for the left and right ear electrodes, respectively. The legend shows the SNR at the fundament frequency (\SI{40}{\hertz}), and star markers indicate statistically significant responses (F-test, p$<$0.05) at \SI{40}{\hertz} and \SI{80}{\hertz}. The figure shows clear and statistically significant grand average ASSR for both ears, with SNR values at \SI{40}{\hertz} of \SI{26}{\decibel} and \SI{28}{\decibel} for the left and right ear electrodes, respectively.

\section{Discussion}
\label{sec:discussion}
This section discusses the factors underlying and limiting the observed electrical performance.

\subsection{Active shielding}
\label{subsec:discussion_active_shielding}
Active shielding has previously been shown to effectively suppress capacitive interference coupled to electrode leads \cite{Jiang2018}. The results presented here confirm these findings and quantitatively compare an actively driven shield with an electrically floating shield under controlled conditions. Active shielding reduced the interference-coupling gain by \SIrange{64}{67}{\decibel} across the measured frequency range, demonstrating highly effective suppression of capacitive coupling. The attenuation was nearly constant within the investigated frequency range (\SIrange{0.1}{500}{\hertz}), indicating that the shielding performance is largely independent of frequency.

\subsection{Common-mode rejection}
\label{subsec:discussion_cmrr}
The frequency-dependent reduction in CMRR is consistent with the common-mode-to-differential conversion caused by impedance imbalance, as described in Section~\ref{subsec:design_commonmode_rejection}. The CMRR decreases by approximately \SI{20}{\decibel /decade} in the relevant regions, as expected from the voltage division between the imbalance resistor, R, and the predominantly capacitive input impedance. At lower frequencies and smaller impedance imbalances, the CMRR is instead limited by buffer gain mismatch. The estimated gain mismatch of \SI{0.020}{\percent} is well below the \SI{0.05}{\percent} specified for the buffer (AD8244).
In the regions where the CMRR is dominated by impedance mismatch, the interquartile range is generally smaller, indicating both a robust measurement setup and consistent performance across channels and PCBs.

Mismatch in the differential filter and the finite input impedance of the PGA could also contribute to a reduction in CMRR, particularly near the filter corner frequency of \SI{970}{\hertz}. However, no such effect was observed within the measured frequency range. This is consistent with theoretical calculations, which predict a CMRR of the differential filter above \SI{112}{\decibel} for frequencies below \SI{500}{\hertz}, see the supplemental material for details. The CMRR of the PGA and ADC (ADS1299) is specified as \SI{140}{\decibel} in the datasheet. 
This value is without impedance mismatch. Because the PGA is driven by low-impedance buffers in the implemented circuit, this condition is representative of the present design; it would not hold if electrodes were connected directly to the PGA.
Both values are substantially higher than the measured CMRR, indicating that neither the differential filter nor the PGA and ADC constituted the dominant limitation.

The common-mode feedback circuit had a clear effect on the CMRR, improving it by up to \SI{30}{\decibel} at low frequencies. With an electrode impedance imbalance of \SI{1}{\mega\ohm}, a CMRR of \SI{97.3}{\decibel} was achieved at \SI{10}{\hertz}. The effect decreases with increasing frequency, as expected from the low-pass characteristic of the common-mode feedback circuit, which has a corner frequency of $(2\pi\cdot \SI{1.1}{\nano\farad}\cdot\SI{940}{\kilo\ohm})^{-1}=\SI{154}{\hertz}$.

\subsection{Input impedance}
\label{subsec:discussion_inputZ}
The measurements confirm that input impedance is an important factor in common-mode rejection. However, for the current front-end design, the CMRR is also limited by gain mismatches between channels, as discussed above. For dry-contact Ag/AgCl electrodes (Ø4 mm) placed in the ear, the electrode-skin impedance can be in the range of \SI{1}{\mega\ohm} at low frequencies and \SI{100}{\kilo\ohm} at higher frequencies \cite{Kappel2022elec}. Since the impedances of individual electrodes can differ substantially, the resulting impedance mismatches can be expected to be of the same order of magnitude as the impedances themselves.
Consequently, in physiological recordings with dry-contact electrodes, the achievable CMRR is likely constrained by practical limits on both gain matching and input impedance.

The measured capacitive component of the input impedance, at \SI{5.1}{\pico\farad}, is slightly higher than the \SI{4}{\pico\farad} specified in the datasheet for the AD8244 buffer. The source of this discrepancy cannot be determined from the current measurements. However, it may be explained by additional capacitance from the ESD suppressor and from the PCB layouts of both the front-end and the test board. In addition, buffer gain tolerances may result in non-ideal suppression of the capacitance between the shield and signal conductor. The low variation between measurements indicates that the input impedance is consistent across channels and PCBs. The AD8244 datasheet specifies a resistive input component of \SI{10}{\tera\ohm}. This could not be verified, because the capacitive component still dominates the input impedance at \SI{0.1}{\hertz}, the lowest frequency at which the setup provided sufficient signal-to-noise ratio. The measurements therefore only show that the resistive component exceeds \SI{231}{\giga\ohm}.

\subsection{Noise}
\label{subsec:discussion_noise}
The noise measurements show that the noise power increases with increasing resistance, which is expected due to the increase in thermal noise of the resistor and current noise from the buffer flowing through the resistor. At frequencies below \SI{1}{\hertz}, the measured noise exhibits a 1/f characteristic, indicating that it is dominated by noise contributions from the ADC and buffer circuitry, as thermal noise has a flat power spectrum.

The noise with a resistor of \SI{0}{\ohm} represents the input-referred noise of the circuit, which is dominated by the ADC and buffers. With reference to Fig. \ref{fig:AnalogFrontEndDesign}, the signal from channel $n$, referenced to channel 1, passes through a total of four buffer stages. This results in a theoretical voltage noise of \SI{0.29}{\micro\volt}$_\mathrm{rms}$ from 0.1 to \SI{70}{\hertz}, see the supplemental material for details. According to the ADC datasheet, the ADC contributes \SI{0.40}{\micro\volt}$_\mathrm{rms}$ when operated at a PGA gain of 24 and a sampling rate of \SI{2}{\kilo\hertz}. Thus, the total noise for these ADC settings is theoretically given by $\sqrt{0.29^2+0.40^2}=\SI{0.50}{\micro\volt}_\mathrm{rms}$ as compared to the measured value of \SI{0.70}{\micro\volt}$_\mathrm{rms}$. When the gain is reduced to 8, the noise theoretically increases to \SI{0.63}{\micro\volt}$_\mathrm{rms}$, as compared to the measured value of \SI{0.74}{\micro\volt}$_\mathrm{rms}$. Thus, both the theoretical and measured noise increase as the gain is reduced, which is expected due to the higher input-referred noise of the ADC at lower gain settings. The source of the discrepancy between the theoretical and measured values cannot be determined from the present measurements. However, part of the difference may be attributed to differences between the characterization conditions used in this work and those used for the ADC datasheet specifications. In the datasheet, the noise is characterized with the ADC inputs shorted, whereas in this work the inputs are connected to the analog input circuitry of the EEG front-end.

For a resistance of \SI{1}{\mega\ohm}, the noise spectrum is dominated by thermal noise above \SI{1}{\hertz}, whereas the 1/f characteristics observed below \SI{1}{\hertz} suggest contributions from active components, likely the buffers and ADC. The noise power spectrum for R=\SI{1}{\giga\ohm} is close to the calculated thermal noise, indicating that the noise is dominated by the thermal noise of the resistor and not the current noise. Therefore, it is not possible to estimate the current noise from the measurements. 

The thermal noise of a resistor increases with the square root of the resistance, whereas the noise voltage produced by the current noise increases in proportion to it. The two contributions are therefore equal at $R = 4kT/i_\mathrm{n}^2$, which is approximately \SI{25}{\giga\ohm} for $T=\SI{295}{\kelvin}$ and the input current noise density of the buffer, $i_\mathrm{n}=\SI{0.8}{\femto\ampere\per\sqrt{\hertz}}$.
Thus, the current noise has no significant influence on noise performance across the range of practical electrode impedances.

All noise measurements show a low-pass characteristic with a corner frequency between \SI{500}{} and \SI{700}{\hertz}, which is likely due to the digital decimation filter of the ADC.

\subsection{Experimental study with dry-contact ear-EEG}
\label{subsec:discussion_assr}
The front-end captured physiologically relevant EEG activity with dry-contact ear electrodes, as shown by statistically significant ASSR components at the fundamental frequency (\SI{40}{\hertz}) and the second harmonic (\SI{80}{\hertz}) in recordings from both ears. The measured noise floor is comparable to that reported in previous dry-contact ASSR studies \cite{Kappel2018dry}, indicating that the proposed front-end achieves noise performance on par with existing dry-contact ear-EEG systems. Collectively, these results support the suitability of the proposed front-end for high-quality dry-contact ear-EEG recordings.

\subsection{Perspectives of the EEG front-end}
\label{subsec:perspectives}
The EEG front-end provides a basis for developing compact, high-performing, and cost-effective EEG systems. The PCB architecture enables multiple boards to be daisy-chained to share reference and common-mode feedback circuitry. This allows the channel count to be scaled as needed, while the serial peripheral interface (SPI) facilitates integration with a wide range of microcontrollers and FPGAs.
The front-end PCB and electrode-connection FPC can be manufactured using standard PCB processes, making the design readily reproducible and accessible to researchers in the field.
The connector is designed to preserve active shielding while interfacing with coaxial cables, making the front-end suitable for use with passive electrodes. Together, these features offer flexibility in scaling and integrating the front-end into different EEG applications. The schematic, PCB layout, and characterization data provided in this work can serve as a reference for future EEG system development, enabling researchers to build upon the presented design for their specific applications.

\section{Conclusion}
A novel EEG front-end with active shielding was developed and characterized for recordings with dry-contact electrodes.
Active shielding of the front-end suppressed capacitive interference coupling to the electrode leads by \SIrange{64}{67}{\decibel}. With common-mode feedback enabled, the CMRR at \SI{10}{\hertz} was \SI{104}{\decibel} without impedance mismatch, and a \SI{1}{\mega\ohm} mismatch reduced it by only \SI{6.7}{\decibel}, to \SI{97.3}{\decibel}. The effective input capacitance was \SI{5.1}{\pico\farad}, giving an input impedance at \SI{10}{\hertz} of \SI{3.19}{\giga\ohm}, exceeding typical dry-electrode impedances by more than three orders of magnitude. The input-referred noise was \SI{0.70}{\micro\volt}$_\mathrm{rms}$ over \SIrange{0.1}{70}{\hertz}. The input current noise did not limit the noise performance, as thermal noise dominated even for a source resistance of \SI{1}{\giga\ohm}, three orders of magnitude above typical dry-contact electrode impedances.

Finally, statistically significant \SI{40}{\hertz} auditory steady-state responses were obtained in EEG recordings from 50 participants with dry-contact ear electrodes. Altogether, these results indicate that the front-end is well suited for recordings with high-impedance dry-contact electrodes, such as ear-EEG.

\section*{Acknowledgment}
This research was supported by the Center for Ear-EEG, Aarhus University.

\bibliographystyle{IEEEtran}
\bibliography{Bibliography}


\clearpage
\onecolumn

\setcounter{section}{0}
\setcounter{subsection}{0}
\setcounter{figure}{0}
\setcounter{table}{0}
\setcounter{equation}{0}
\setcounter{footnote}{0}
\renewcommand{\theHsection}{S.\arabic{section}}
\renewcommand{\theHfigure}{S.\arabic{figure}}
\renewcommand{\theHtable}{S.\arabic{table}}
\renewcommand{\theHequation}{S.\arabic{equation}}

\markboth{Supplementary Material: EEG Front-End With Active Shielding for Dry-Contact Electrode Recordings}{}

\RestoreMaketitle
\title{Supplementary Material: EEG Front-End With Active Shielding for Dry-Contact Electrode Recordings}
\author{Simon L. Kappel\textsuperscript{*},~\IEEEmembership{Member,~IEEE}, and Preben Kidmose,~\IEEEmembership{Senior~Member,~IEEE}
\thanks{*S. L. Kappel and P. Kidmose are with the Department of Electrical and Computer Engineering, Aarhus University, DK-8200 Aarhus N, Denmark.}
}

\maketitle

\submittednotice

\vspace{-0.5em}
%
\EnableToc
\tableofcontents

\section{Active shielding}
\label{subsec:supplemental_active_shielding}
\begin{figure}[htbp]
	\centering
	\includegraphics[width=\linewidth]{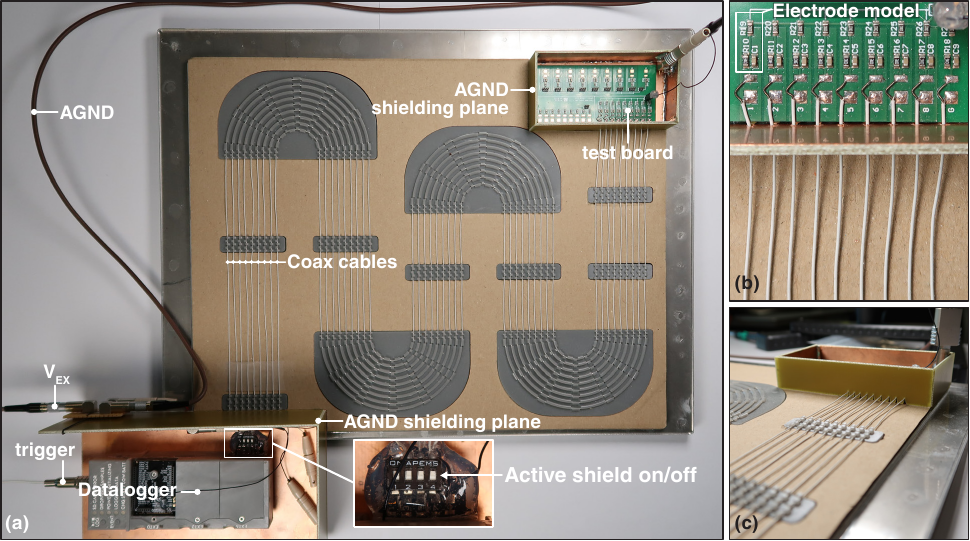}
	\caption{Measurement setup for characterizing the effect of active shielding of the EEG front-end. The front-end PCB was inserted into a datalogger, and one-meter-long coaxial cables were routed between the front-end and the test board, with a constant distance of \SI{5.5}{\milli\meter} between the cables and the excitation plane. The datalogger and the test board were each enclosed by shielding planes connected to AGND to minimize capacitive coupling of the excitation signal. (a) Overview of the setup. (b) Close-up of the test board with electrode model. (c) Close-up of the coaxial cables exiting the test board.}
	\label{fig:active-shielding-setup}
\end{figure}

The measurement setup used to characterize the effect of active shielding is shown in Fig. \ref{fig:active-shielding-setup}. The setup implements the experimental configuration described in the manuscript. The EEG front-end PCB was inserted into a datalogger, which provided power and logged data to an SD card. To minimize capacitive coupling of the excitation signal, $V_{\mathrm{EX}}$, to the datalogger, the datalogger was shielded using planes connected to analog ground (AGND).

One-meter-long coaxial cables were routed along the surface of the setup to reduce the footprint of the excitation plane and the overall setup. The distance between each coaxial cable and the excitation plane was approximately \SI{5.5}{\milli\meter} along the entire cable path. The cables were connected to a test board implementing an electrode model for each of the eight channels. The test board was placed inside a shielded box connected to AGND to minimize capacitive coupling of the $V_{\mathrm{EX}}$ signal to the board. The shielded box was created using shielding planes and was open in the top, as shown in Fig. \ref{fig:active-shielding-setup}. DIP switches were used to connect or disconnect the shield of each coaxial cable; Fig. \ref{fig:active-shielding-setup}(a) shows four of the eight switches.

\section{Common-mode rejection}
\label{subsec:supplemental_cmrr}
\begin{figure}[htbp]
	\centering
	\includegraphics[width=\linewidth]{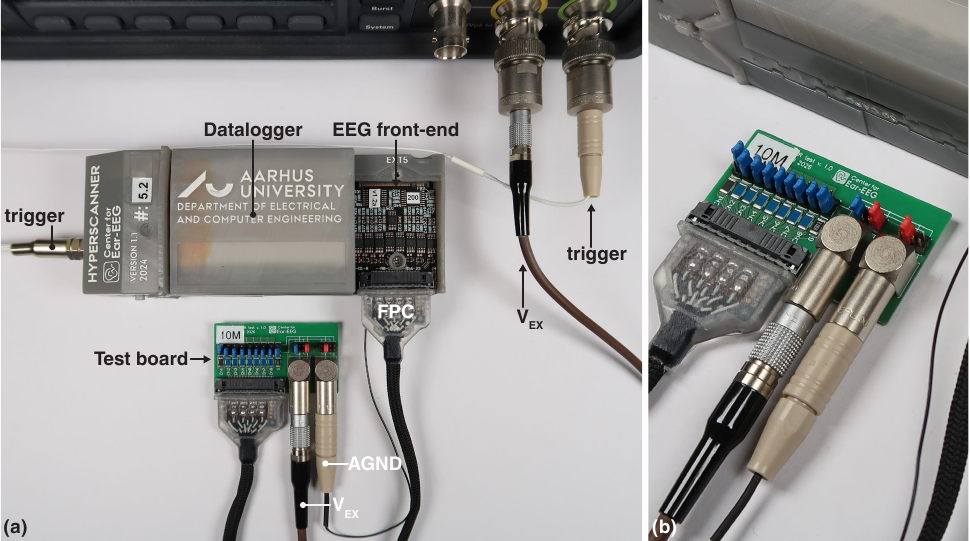}
	\caption{Measurement setup for characterizing the common-mode rejection of the EEG front-end. The front-end PCB was inserted into a datalogger, which provided power and logged data to an SD card. The EEG front-end was connected to a test board, which implemented the resistor values under test and provided an input for the waveform generator that created the excitation signal, $V_{\mathrm{EX}}$. The waveform generator also provided a trigger signal. (a) Overview of the setup. (b) Close-up of the test board with resistor values.}
	\label{fig:cmrr-setup}
\end{figure}

The measurement setup used to characterize the common-mode rejection of the EEG front-end is shown in Fig. \ref{fig:cmrr-setup}. The setup implements the experimental configuration described in the manuscript. The EEG front-end PCB was inserted into a datalogger, which provided power and logged data to an SD card. The electrode inputs of the EEG front-end was connected to a test board, which implemented the resistor values under test and provided an input for the waveform generator that created the excitation signal, $V_{\mathrm{EX}}$. The waveform generator also provided a trigger signal, which was recorded together with the data from the front-end. For the analysis, the data was segmented into windows based on the trigger signal, allowing averaging to reduce the effect of noise. A test board was created for each of the tested resistor values, and jumpers on the test board were used to configure the routing of $V_{\mathrm{EX}}$ and AGND.

\vspace{-1em}
\subsection{Common-mode rejection of the differential filter}
\label{subsec:supplemental_cmrr_theory}
\begin{figure}[htbp]
	\centering
	\includegraphics[width=0.35\linewidth]{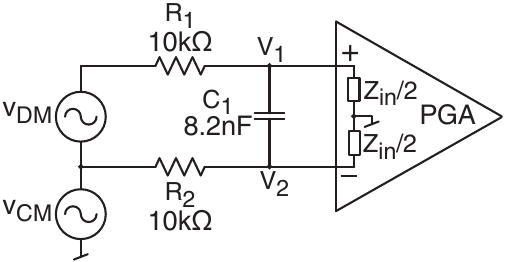}
	\caption{Theoretical model of the differential filter interfacing with the PGA.}
	\label{fig:cmrr-model}
\end{figure}

The common-mode rejection ratio (CMRR) of the differential filter was calculated using the model shown in Fig. \ref{fig:cmrr-model}.

\begin{figure}[htbp]
	\centering
	\includegraphics[width=0.78\linewidth]{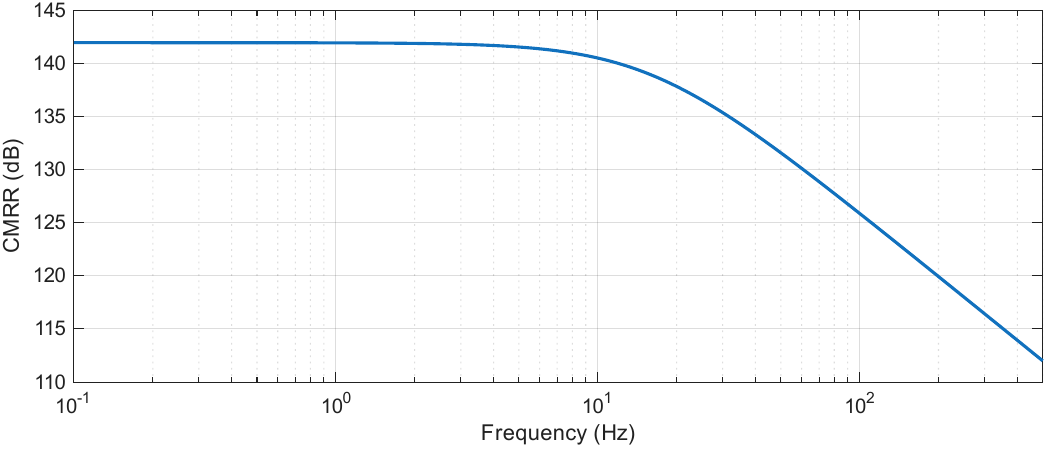}
	\caption{Frequency-dependent CMRR of the differential filter, for $R_1$ and $R_2$ with a 0.1\% tolerance.}
	\label{fig:cmrr-model_result}
\end{figure}

The datasheet of the ADS1299, which implements the PGA, specifies an input impedance corresponding to a resistor and a capacitor in parallel, with values of $R_{\mathrm{in}}=\SI{500}{\mega\ohm}$ and $C_{\mathrm{in}}=\SI{20}{\pico\farad}$. The input impedance is thus modeled as 
\[
	Z_{\mathrm{in}}(\omega) = \left(\frac{1}{R_{\mathrm{in}}} + j\omega\cdot C_{\mathrm{in}}\right)^{-1}= \left(\frac{1}{\SI{500}{\mega\ohm}} + j\omega\cdot \SI{20}{\pico\farad}\right)^{-1}.
\]
\\
\textbf{Common-mode gain}\\
To calculate the common-mode gain, the differential-mode source, $V_{\mathrm{DM}}$, is turned off.\\
$V_{1,\mathrm{CM}}$ and $V_{2,\mathrm{CM}}$ are the node voltages at the inputs of the PGA, and can be analyzed using Kirchhoff's current law as follows:
\[
	\mathbf{A}\cdot \mathbf{x} = \mathbf{b},
\]
where
\[
	\mathbf{A} =
	\begin{bmatrix}
		R_1(\frac{1}{R_1} + j\omega\cdot C_1 + \frac{2}{Z_{\mathrm{in}}(\omega)}) & -j\omega \cdot R_1 \cdot C_1 \\
		-j\omega\cdot R_2 \cdot C_1 & R_2(\frac{1}{R_2} + j\omega\cdot C_1 + \frac{2}{Z_{\mathrm{in}}(\omega)})
	\end{bmatrix},
	\qquad
	\mathbf{x} =
	\begin{bmatrix}
		V_{1,\mathrm{CM}} \\
		V_{2,\mathrm{CM}}
	\end{bmatrix},
	\qquad
	\mathbf{b} =
	\begin{bmatrix}
		V_{\mathrm{CM}} \\
		V_{\mathrm{CM}}
	\end{bmatrix}.
\]
The differential output caused by the common-mode source can be calculated using Cramer's rule, where $\mathbf{A}_1$ and $\mathbf{A}_2$ denote $\mathbf{A}$ with its first and second column, respectively, replaced by $\mathbf{b}$, yielding
\begin{equation}	
	\begin{split}	
	V_{\mathrm{diff},\mathrm{CM}}(\omega) &= V_{1, {\mathrm{CM}}}(\omega) - V_{2,{\mathrm{CM}}}(\omega) = \frac{\det(\mathbf{A}_1)-\det(\mathbf{A}_2)}{\det(\mathbf{A})}\\
	&= \frac{2 V_{\mathrm{CM}} Z_{\mathrm{in}}(\omega) \left(R_{2} - R_{1}\right)}{4 R_{1} R_{2} + (Z_{\mathrm{in}}(\omega))^{2} \left(j C_{1} R_{1} \omega + j C_{1} R_{2} \omega + 1\right) + 2 Z_{\mathrm{in}}(\omega) \left(2 j C_{1} R_{1} R_{2} \omega + R_{1} + R_{2}\right)}
	\end{split}
\label{eq:v_diff_cm}
\end{equation}
The common-mode gain can then be calculated as
\begin{equation}
	A_{\mathrm{CM}}(\omega) = \frac{V_{\mathrm{diff},\mathrm{CM}}(\omega)}{V_{\mathrm{CM}}(\omega)} = \frac{2 Z_{\mathrm{in}}(\omega) \left(R_{2} - R_{1}\right)}{4 R_{1} R_{2} + (Z_{\mathrm{in}}(\omega))^{2} \left(j C_{1} R_{1} \omega + j C_{1} R_{2} \omega + 1\right) + 2 Z_{\mathrm{in}}(\omega) \left(2 j C_{1} R_{1} R_{2} \omega + R_{1} + R_{2}\right)}.
\label{eq:a_cm}
\end{equation}
\\
\textbf{Differential-mode gain}\\
The differential-mode gain is calculated with the common-mode source turned off. Assuming that the input impedance of the PGA is much higher than the impedance of $C_1$, $Z_{\mathrm{in}}(\omega) \gg 1/(C_1 j\omega)$, the differential-mode gain can be calculated with voltage division, yielding
\begin{equation}
	A_{\mathrm{DM}}(\omega) = \frac{V_{1,{\mathrm{DM}}}(\omega)-V_{2,{\mathrm{DM}}}(\omega)}{V_{\mathrm{DM}}(\omega)} = \frac{\frac{1}{C_1 j\omega}}{\frac{1}{C_1 j\omega} + R_1 + R_2}
	= \frac{1}{1 + C_1 j\omega(R_1 + R_2)}.
\label{eq:a_dm}
\end{equation}
\\
\textbf{Common-mode rejection ratio}\\
The CMRR is then calculated as the ratio between the differential-mode gain and the common-mode gain, expressed in decibels:
\begin{equation}
	\mathrm{CMRR}_{\mathrm{dB}}(\omega) = 20\log_{10}\!\left(\left|\frac{A_{\mathrm{DM}}(\omega)}{A_{\mathrm{CM}}(\omega)}\right|\right).
\label{eq:cmrr}
\end{equation}
\\
If $R_1=R_2$, the common-mode rejection ratio (CMRR) is infinite, because the common-mode gain is zero as evident from the numerator of Eq. \eqref{eq:a_cm}. However, in practice, the resistor values are not perfectly matched, and thus the CMRR is limited by the mismatch. The differential filter of the EEG front-end was implemented with a resistor tolerance of \SI{0.1}{\percent}. To characterize the extreme of this tolerance, calculations were performed for $R_1=\SI{10}{\kilo\ohm}\cdot 1.001$ and $R_2=\SI{10}{\kilo\ohm}\cdot 0.999$. Fig. \ref{fig:cmrr-model_result} shows the CMRR for this mismatch from \SIrange{0.1}{500}{\hertz}, where frequency, $f = \omega / (2\pi)$. At \SI{10}{\hertz}, the calculated CMRR was \SI{140}{\decibel}, and at \SI{500}{\hertz} it was \SI{112}{\decibel}.

\section{Noise}
\label{subsec:supplemental_noise}
\begin{figure}[htbp]
	\centering
	\includegraphics[width=\linewidth]{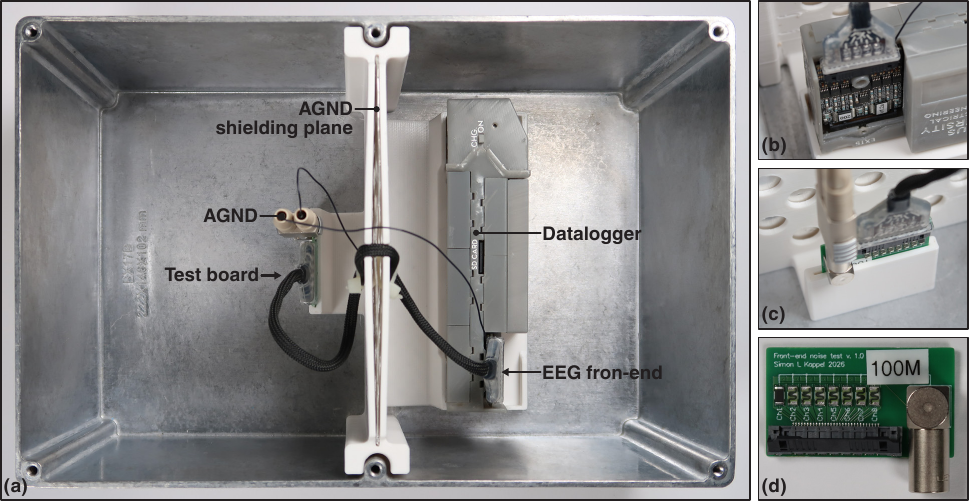}
	\caption{Measurement setup for noise characterization of the EEG front-end. The EEG front-end PCB was inserted into a datalogger, which provided power and logged data to an SD card. To minimize coupling of external noise to the circuit, the setup was placed inside a shielded box. To limit noise coupling from the datalogger to the test board, a shielding plane connected to AGND was implemented in the center of the box. (a) Overview of the setup. (b) Close-up of the EEG front-end inserted into a datalogger. (c) Close-up of the test board mounted in the shielded box. (d) Close-up of the test board.}
	\label{fig:noise-setup}
\end{figure}

The measurement setup used to characterize the noise of the EEG front-end is shown in Fig. \ref{fig:noise-setup}. The setup implements the experimental configuration described in the manuscript. The EEG front-end PCB was inserted into a datalogger, which provided power and logged data to an SD card. To minimize coupling of external noise to the circuit, the setup was placed inside a shielded box. To limit noise coupling from the datalogger to the test board, a shielding plane connected to AGND was implemented in the center of the box. A test board was created for each of the tested resistor values. Each test board featured an FPC connector for the EEG front-end as well as a LEMO 00 connector for the AGND.

\subsection{Theoretical noise calculation}
\label{subsec:supplemental_theoretical_noise}
\begin{figure}[!t]
	\centering
	\includegraphics[width=0.6\linewidth]{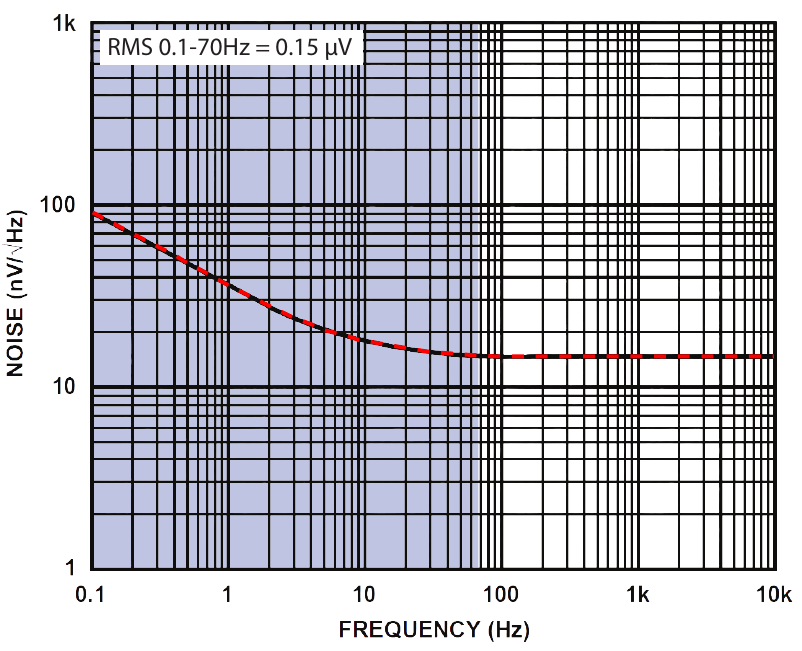}
	\caption{Voltage noise spectral density vs. frequency for the AD8244 buffer, modified from Figure 27 in the AD8244 datasheet. The dashed line indicates a trace of the curve, which was used to calculate the RMS noise. The RMS noise from 0.1 to 70 Hz (blue shaded region) is given in the top left. }
	\label{fig:AD8244-noise}
\end{figure}

The theoretical noise of the EEG front-end was calculated using datasheet values for the AD8244 buffer and the ADS1299 ADC. The voltage noise spectral density of the AD8244 buffer is shown in Fig. \ref{fig:AD8244-noise}, where the dashed line is a trace of the curve used to calculate the RMS noise. The RMS noise from 0.1 to 70 Hz (blue shaded region) was calculated as \SI{0.15}{\micro\volt}$_\mathrm{rms}$. The total noise of the EEG front-end was calculated using Eq. \eqref{eq:total-noise}, 

\begin{equation}
\label{eq:total-noise}
e_{\mathrm{n,total}} = \sqrt{4\cdot e_{\mathrm{n,AD8244}}^{\,2} + e_{\mathrm{n,ADS1299}}^{\,2}}
\end{equation}

where the factor 4 accounts for the four buffer stages in the signal path, $e_{\mathrm{n,AD8244}}$ is the RMS noise of the AD8244 buffer and $e_{\mathrm{n,ADS1299}}$ is the RMS noise of the ADS1299, given in the datasheet for different gain values from \SI{0.01}{\hertz} to \SI{70}{\hertz}. The total theoretical noise is given in Table \ref{tab:theoretical-noise} for different gain values.
\begin{table}[h]
	\centering
	\caption{Theoretical noise of the EEG front-end for different gain values. The AD8244 noise is integrated from \SIrange{0.1}{70}{\hertz}, and the ADS1299 noise is the datasheet value for \SIrange{0.01}{70}{\hertz}.}
	\label{tab:theoretical-noise}
	\begin{tabular}{|c|c|c|}
		\hline
		\textbf{Gain} & $\mathbf{e_{\mathrm{n,ADS1299}}}$ & $\mathbf{e_{\mathrm{n,total}}}$ \\
		\hline\hline
		8 & \SI{0.56}{\micro\volt}$_\mathrm{rms}$ & \SI{0.63}{\micro\volt}$_\mathrm{rms}$ \\
		24 & \SI{0.40}{\micro\volt}$_\mathrm{rms}$ & \SI{0.50}{\micro\volt}$_\mathrm{rms}$ \\
		\hline
	\end{tabular}
\end{table}

\section{PCB implementation}
\label{subsec:supplemental_pcb_implementation}
\begin{figure}[ht]
    \centering
    \includegraphics[width=0.6\linewidth]{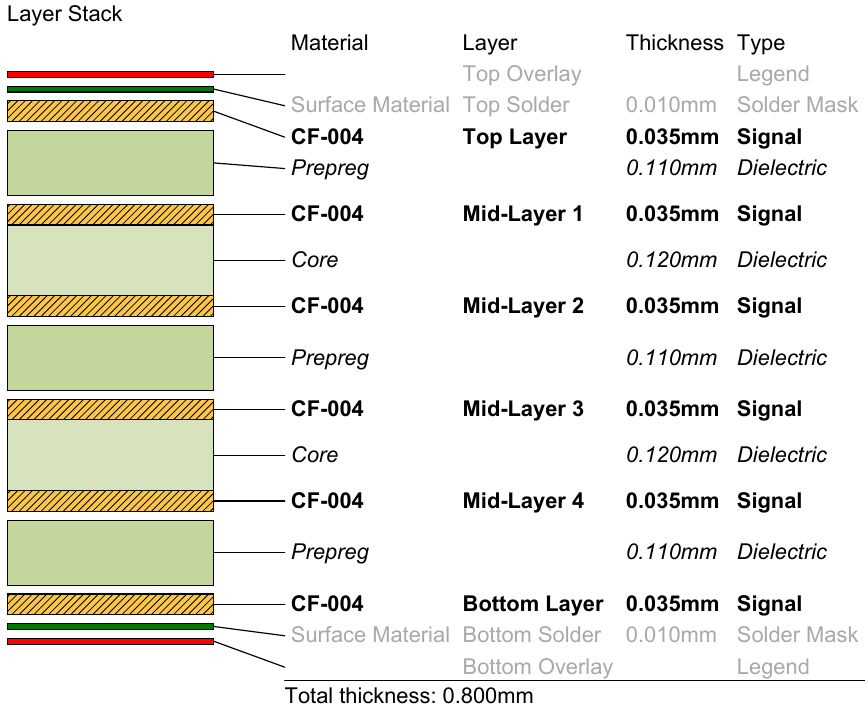}
    \caption{PCB layer stack-up.}
    \label{fig:pcb_layer_stack}
\end{figure}

\begin{figure}[ht]
    \centering
    \includegraphics[width=0.8\linewidth]{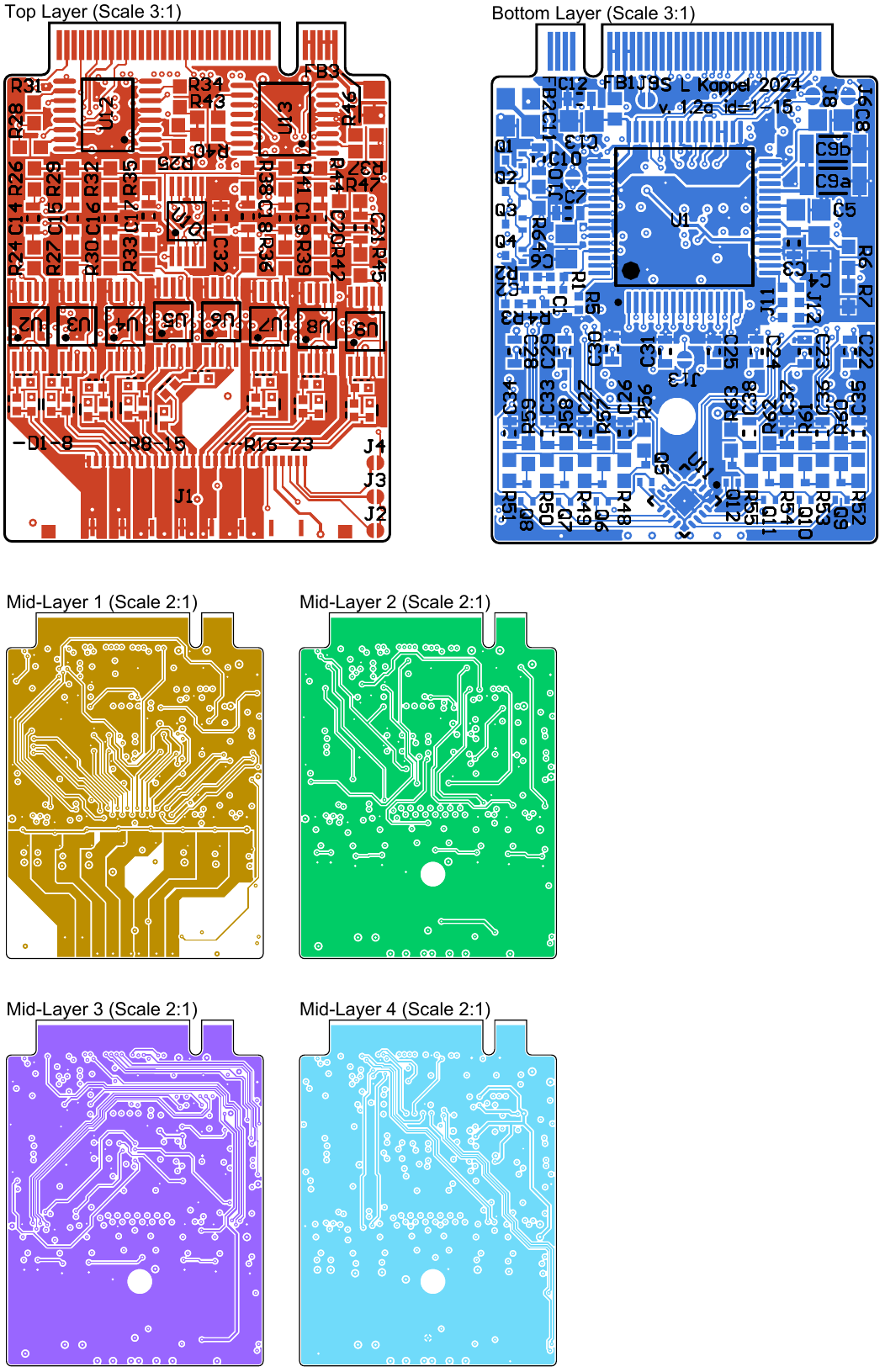}
    \caption{PCB layer layout.}
    \label{fig:pcb_layers} 
\end{figure}

\begin{figure}[ht]
    \centering
    \includegraphics[width=\linewidth]{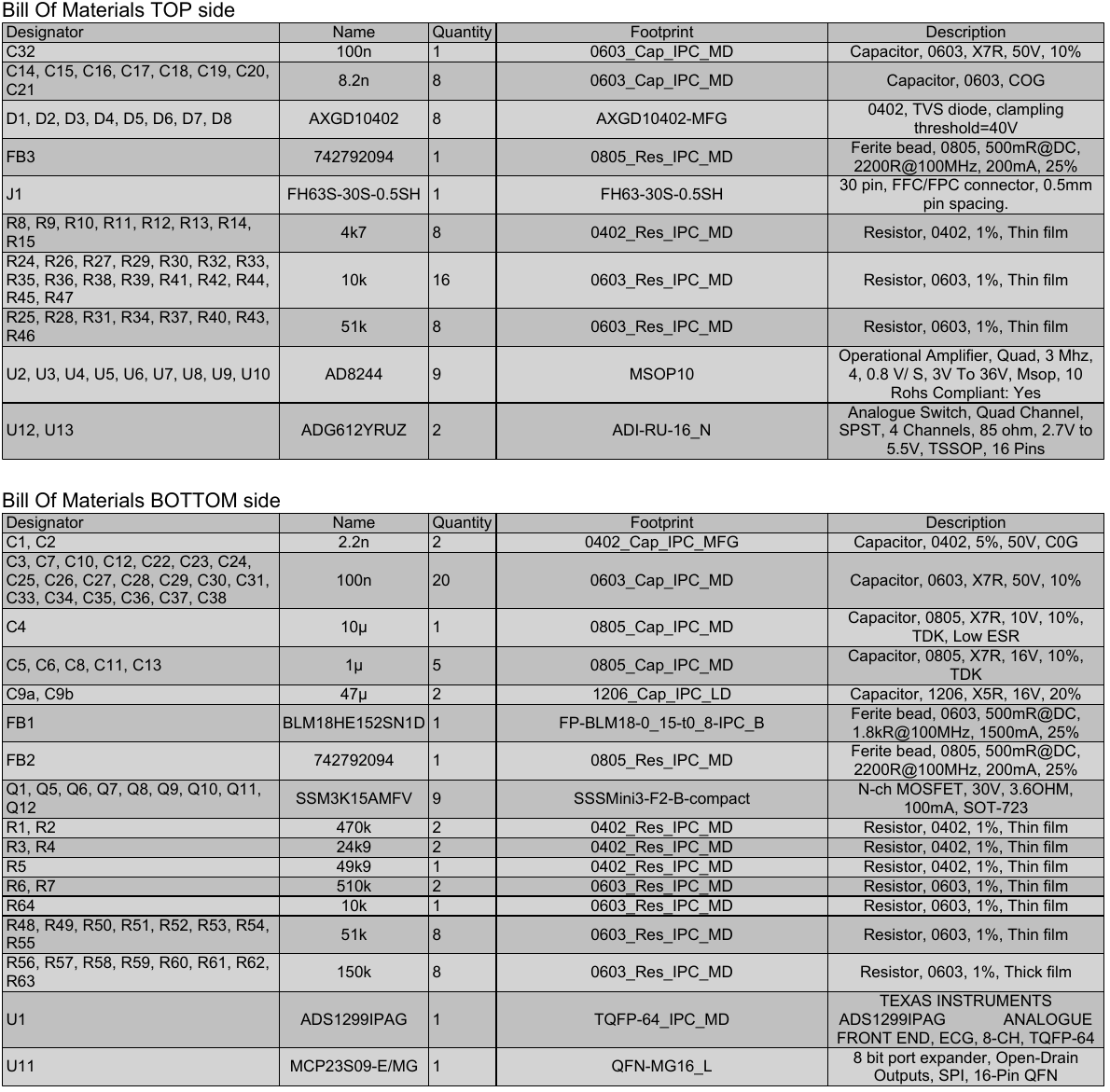}
    \caption{Bill of materials for the PCB.}
    \label{fig:pcb_bom}
\end{figure}

The EEG front-end was implemented on a 6-layer PCB with a thickness of \SI{0.8}{\milli\meter} with the specifications given in \mbox{Table \ref{tab:pcb_parameters}}. The PCB layer stack-up is shown in \mbox{Fig. \ref{fig:pcb_layer_stack}}, and the layout of each layer is shown in \mbox{Fig. \ref{fig:pcb_layers}}. The bill of materials for the PCB is shown in \mbox{Fig. \ref{fig:pcb_bom}}. 
\begin{table}[htbp]
    \centering
    \caption{PCB manufacturing parameters.}
    \label{tab:pcb_parameters}
    \begingroup
    \rowcolors{2}{gray!15}{white}
    \begin{tabular}{p{0.3\linewidth} p{0.3\linewidth}}
        \hline
        \textbf{Parameter} & \textbf{Specification} \\
        \hline
        Number of layers & 6 layers \\
        Material & FR-4, TG150 \\
        Thickness & 0.8~mm \\
        Minimum track/spacing & 0.1~mm \\
        Minimum hole size & $\geq 0.2$~mm \\
        Solder mask & Black \\
        Silkscreen & White \\
        Edge connector beveling & Yes, $20^\circ$ \\
        Edge connector plating & Hard-gold (Au: 10~\textmu in; Ni: 120~\textmu in)\\
        Surface finish & Immersion gold (ENIG), 1~\textmu in \\
        Finished copper & 1~oz Cu (inner copper: 1~oz) \\
        Board-outline tolerance & 0.05~mm \\
        \hline
    \end{tabular}%
    \endgroup
\end{table}

\section{Schematic}
\label{subsec:supplemental_schematic}
The schematic of the EEG front-end is given on the following pages. An interactive version is available at \url{https://www.ece.au.dk/eeg-front-end}.
\includepdf[pages=-,fitpaper=true]{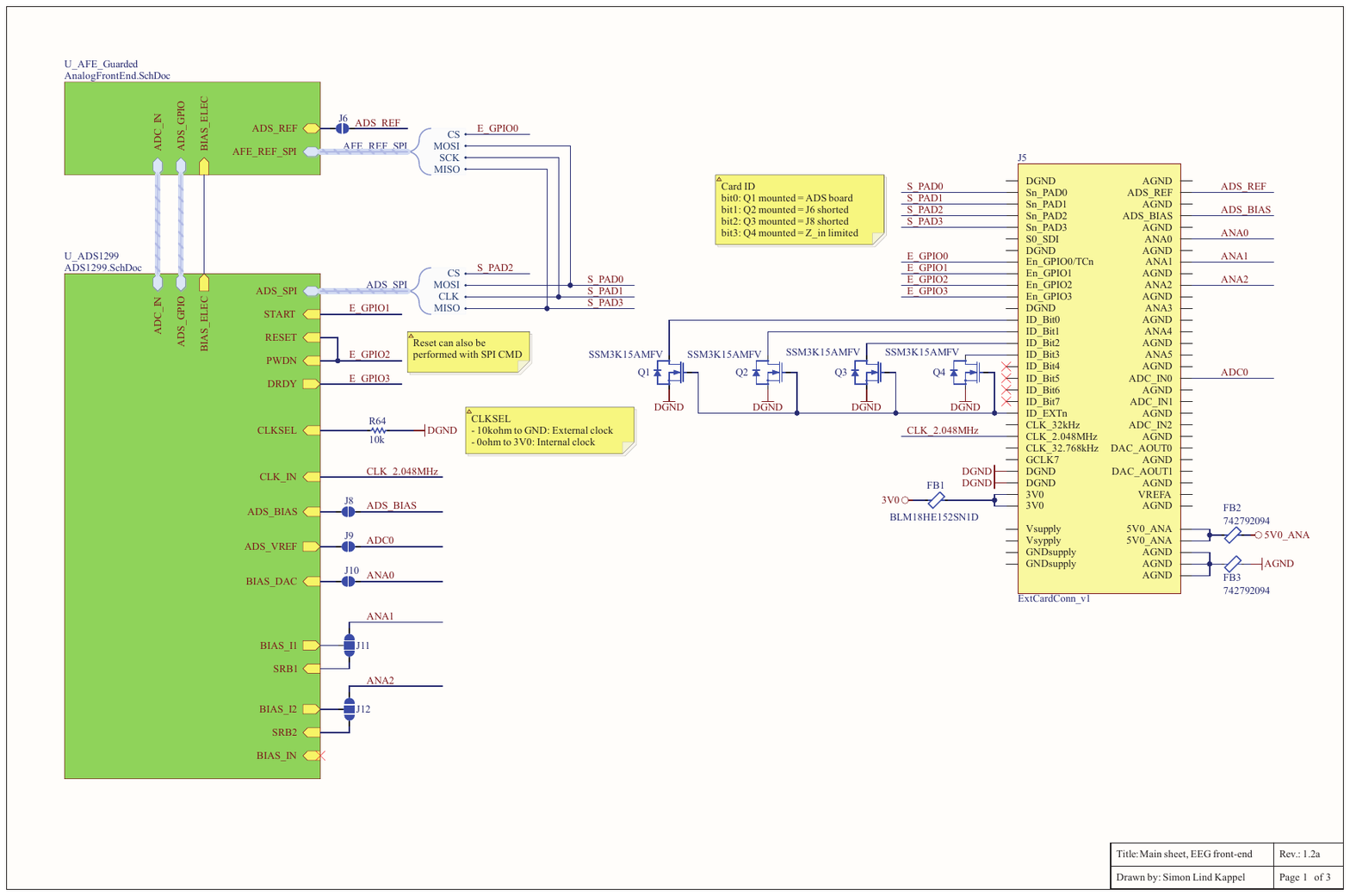}

\end{document}